\documentclass{aa}  

\usepackage{graphicx}
\usepackage{txfonts}
\usepackage{lipsum}
\usepackage{subcaption}         
\usepackage{lscape}             
\usepackage{placeins}           
                                
\usepackage{hyperref}
\usepackage{natbib}
\bibpunct{(}{)}{;}{a}{}{,}

\AtBeginDocument{%
  \nolinenumbers
  \renewcommand\makeLineNumber{}%
}

\begin{document}

   \title{Gaia Data Release 4: Specific processing and validation of pre-main sequence oscillators}


%
\author{S. Leccia \inst{1}\fnmsep\thanks{Corresponding author: silvio.leccia@inaf.it}
          \and V. Ripepi \inst{1}
          \and 
          M. Marconi\inst{1}
          \and
          A. Garofalo\inst{2}
          \and
          R. Molinaro \inst{1}
            \and
          G. Clementini \inst{2}
          \and
          M. Audard\inst{3}
          \and 
          C.\ Chaudet\inst{4}
          \and
          N. Chornay\inst{4}
          \and
          B. Holl\inst{3}
            \and
          G. Jevardat de Fombelle\inst{4}
          \and
          N. Mowlavi\inst{3}
         \and  
          K. Nienartowicz\inst{4,5}
         \and
          L. Rimoldini\inst{4}
          \and 
          P.\ Garc\'ia-Lario\inst{6}
          \and 
          P.\ Gavras\inst{7}
          \and
          D.~W. Evans\inst{8} 
          \and 
          M.\ Riello\inst{8}
          \and
          L. Eyer\inst{3}
          }

\institute{ 
INAF-Osservatorio Astronomico di Capodimonte, Salita Moiariello 16, 80131, Naples, Italy
\and
INAF-Osservatorio di Astrofisica e Scienza dello Spazio, Via Gobetti 93/3, I-40129 Bologna, Italy 
\and
Department of Astronomy, University of Geneva, Chemin Pegasi 51, 1290 Versoix, Switzerland
\and
Department of Astronomy, University of Geneva, Ch. d'Ecogia 16, 1290 Versoix, Switzerland
\and
Sednai S\`arl, 4 Rue de Marbiers, 1204, Geneva, Switzerland      
\and
European Space Agency (ESA),
European Space Astronomy Centre (ESAC),
Camino bajo del Castillo, s/n,
Urbanizaci\'on Villafranca del Castillo,
E-28692 Villanueva de la Ca\~nada, Madrid, Spain
\and
Starion for European Space Agency (ESA),
Camino bajo del Castillo, s/n,
Urbanizaci\'on Villafranca del Castillo,
Villanueva de la Ca\~nada, E-28692 Madrid, Spain
\and
Institute of Astronomy, University of Cambridge, Madingley Road, Cambridge CB3 0HA, UK
}

   \date{Received XXX 30, 20XX}

\abstract
  {Identifying the pre-main sequence (PMS) counterparts of intermediate-mass pulsators -- specifically PMS $\delta$ Scuti, PMS $\gamma$ Doradus, and PMS hybrid variables -- is crucial for testing theoretical evolutionary tracks and providing stringent constraints for asteroseismic models.}
  {We present the first official run of the \textit{PMSOscillator} package developed for \textit{Gaia} Data Release 4 (DR4), aiming to systematically select, classify, and physically validate young pulsating stars.}
  {Processing time-series photometry and XP epoch spectra for Galactic plane sources, our automated pipeline extracted principal pulsation frequencies and $H_\alpha$ equivalent widths. To validate stellar youth, we investigated circumstellar infrared excesses via 2MASS and WISE cross-matches, and performed detailed Spectral Energy Distribution (SED) modeling using VOSA and the \textit{sedfitter} package. Finally, candidates were ranked using a multi-indicator confidence score.}
  {We deliver an official \textit{Gaia} DR4 catalog of 323 PMS oscillators, complemented by an extended sample to reach a total of 563 validated candidates. A comprehensive cross-match with previous literature and the \textit{Gaia} DR4 Specific Object Studies (SOS) YSO pipeline (via the \texttt{vari\_yso} table) reveals 90 completely novel discoveries, which were overlooked by all existing classification schemes. Independent frequency verification using high-cadence TESS data confirms our extractions and highlights \textit{Gaia}'s superior capability in resolving closely spaced peaks thanks to its extended multi-year baseline.}
  {The \textit{PMSOscillator} pipeline is highly complementary to standard YSO searches, efficiently uncovering previously overlooked young pulsators. Future \textit{Gaia} DR5 developments will further automate and expand the census of PMS variables.}
\keywords{Stars: variables: T Tauri, Herbig Ae/Be -- Stars: pre-main sequence --
                Stars: oscillations --
                Catalogs -- 
                Surveys -- Methods: data analysis
               }
   \maketitle
\nolinenumbers

\section{Introduction}

A complete understanding of the star formation process requires the ability to predict how the properties of young stars depend on their initial conditions. Despite significant theoretical and observational efforts, a key challenge remains: the reliable determination of the masses and ages of the youngest pre-main-sequence (PMS) stars once they become optically visible following the main accretion phase. Accurate stellar masses are crucial for investigating the shape of the initial mass function (IMF) and its potential dependence on the properties of the parent molecular cloud. However, obtaining reliable PMS masses remains a formidable task. The only direct method relies on eclipsing binary systems, where component masses can be derived with high precision from radial velocity curves and photometry. Because PMS eclipsing binaries are rare, a widely adopted alternative is to locate stars in the Hertzsprung–Russell (HR) diagram using estimated effective temperatures and luminosities. These positions are then compared with theoretical evolutionary tracks assuming a given chemical composition \citep[e.g.][]{Hillenbrand2004}. 

Despite recent progress in modeling PMS evolution \citep[e.g.,][]{Tognelli2011, Baraffe2015, Choi2016, Spada2017}, significant discrepancies persist among theoretical tracks.  These differences stem from varying treatments of convection, opacity tables, and age zero-points, resulting in not negligible systematic uncertainties in mass and age estimates derived from HR diagrams. Without adequate observational constraints, identifying the correct physical assumptions within evolutionary models is virtually impossible. Independent determinations of PMS masses, ages, and internal structures are therefore essential. In this context, intermediate-mass PMS stars (2–8 $M_\odot$) -- traditionally classified as Herbig Ae/Be stars -- provide a powerful diagnostic tool. As these stars contract toward the zero-age main sequence (ZAMS), they cross the classical instability strip in the HR diagram \citep[e.g.,][]{Marconi1998, Zwintz2014, Steindl2021}. Consequently, they pulsate as $\delta$ Scuti ($\delta$ Sct) variables on timescales of minutes to hours, often exhibiting complex multiperiodicity \citep[e.g.][]{Ripepi2002, Ripepi2006a, Ripepi2006b, Marconi2004, Zwintz2008, Ripepi2011, Zwintz2014, Ripepi2015, Steindl2022}.\\
Furthermore, the observational identification of these intermediate-mass PMS stars is historically prone to ambiguities. As highlighted by \citet{2003AJ....126.2971V}, samples of Herbig Ae/Be candidates often suffer from misclassifications and contamination by more evolved objects. Classical Be stars or post-Asymptotic Giant Branch (post-AGB) stars can easily mimic the H$\alpha$ emission lines and infrared dust excesses typical of young protoplanetary systems. These physical degeneracies add a significant layer of uncertainty to any automated detection algorithm. To break these degeneracies and rule out evolved contaminants, candidate selection cannot rely on single indicators; it must strictly combine precise atmospheric parameters (to exclude hotter Be stars and low-gravity post-MS objects) with accurate geometric distances and multi-wavelength SED modeling to verify the true evolutionary status on the Hertzsprung-Russell diagram.

High-precision photometry from space missions like MOST and CoRoT revealed that intermediate-mass PMS stars can also pulsate as pure $\gamma$ Doradus ($\gamma$ Dor) variables (periods from $\sim 7\text{ h}$ to $\sim 3\text{ d}$) or as hybrid $\delta$ Sct/$\gamma$ Dor pulsators \citep{Ripepi2011, Zwintz2013, Ripepi2015}. While low-frequency oscillations in hot $\delta$ Sct stars were initially thought to be exceptional, continuous space monitoring -- notably from Kepler -- demonstrated that low-frequency modes are widespread across the $\delta$ Sct regime \citep{Balona2014}, though the exact driving mechanisms remain an active area of investigation.
Currently, several dozen PMS pulsators have been identified, though a number still require spectroscopic confirmation of their pre-main sequence nature and photometric verification of their pulsation frequencies. The additional observational constraints provided by stellar pulsations enable detailed asteroseismic modeling of the evolving internal structure of PMS stars \citep[e.g.,][]{Ruoppo2007, DiCriscienzo2008, Casey2013, Zwintz2014, Steindl2021}.
While H$_\alpha$ emission is a classical and powerful observational proxy for stellar youth-tracing active accretion or strong chromospheric activity-it is not an exclusive feature of PMS stars. H$_\alpha$ emission is also prominently found in older, active main-sequence stars, classical Be stars, and highly evolved objects such as Asymptotic Giant Branch (AGB) stars (e.g., \citet{2014MNRAS.439.2211K}). Consequently, relying solely on H$_\alpha$ as a youth indicator introduces severe physical ambiguities. To reliably identify genuine intermediate-mass young pulsators, H$_\alpha$ detections must be strictly coupled with precise atmospheric parameters to rule out hot Be stars and cool AGBs, and combined with robust mid-infrared photometry to confirm the presence of circumstellar dusty disks.\\
In this context, the ESA Gaia mission has provided the unique opportunity of combining accurate geometric distances with homogeneous multi-band photometry, enabling a remarkably precise determination of absolute luminosities and effective temperatures to directly test PMS evolutionary tracks, also allowing us to definitively confirm cluster membership for cluster candidate PMS pulsators.
Within the framework of the \textit{Gaia} Data Processing and Analysis Consortium (DPAC) Coordination Unit 7 (CU7), which is responsible for the variability analysis \citep{DR4-DPACP-255}, the work package dedicated to Pre-Main-Sequence (PMS) oscillators focuses on two primary goals:
 1) To systematically classify young intermediate-mass stars based on their light-curve behavior into $\delta$ Scuti, $\gamma$ Doradus, or hybrid $\delta$ Sct/$\gamma$ Dor pulsating categories; 2) To derive precise characteristics of the detected modes—such as peak frequencies, amplitudes, and phases—from multi-epoch Gaia photometry, incorporating these reliable parameters into the official output Gaia catalogue to facilitate future asteroseismic modeling and population studies.

The paper is organized as follows. In Sect.~\ref{sec:pipeline}, we outline the overall architecture of the SOS-PMS pipeline, detailing its selection criteria, frequency analysis methodology, and automated classification scheme. In Sect.~\ref{sec:ApplicationPipeline}, we describe the application of this pipeline to the \textit{Gaia} DR4 dataset, including the multi-wavelength photometric color selections. In Sect.~\ref{sec:OfficialCatalog}, we present the resulting catalog along with the recovered sample of candidates identified through our systematic re-analysis. Section~\ref{sec:validation} details the multi-indicator validation framework, combining empirical photometric grading with physical SED modeling. In Sect.~\ref{sec:tess_comparison}, we validate our extracted frequencies using independent high-cadence TESS observations. In Sect.~\ref{sec:literature_crossmatch}, we present a cross-match with literature catalogs of young stellar objects. Finally, in Sect.~\ref{sec:conclusions}, we summarize our main findings and discuss future developments for \textit{Gaia} DR5. Supplementary material and comprehensive datasets are provided in the Appendices. Appendix~\ref{sec:appendix_A} contains excerpts of the master catalogs alongside detailed validation tables for the literature and TESS cross-matches. Appendix~\ref{sec:appendix_B} presents the astrometric compatibility analysis between our candidates and their host star-forming regions. Lastly, Appendix~\ref{sec:appendix_C} details the spectroscopic validation of the sample, highlighting typical $H\alpha$ line morphologies and offering an independent verification of our photometric classification through an unsupervised machine learning clustering of the \textit{Gaia} XP spectra.
\section{\textbf{The PMS Oscillator pipeline}}
\label{sec:pipeline}
\begin{figure*}[htbp]
\centering
\includegraphics[width=1\linewidth]{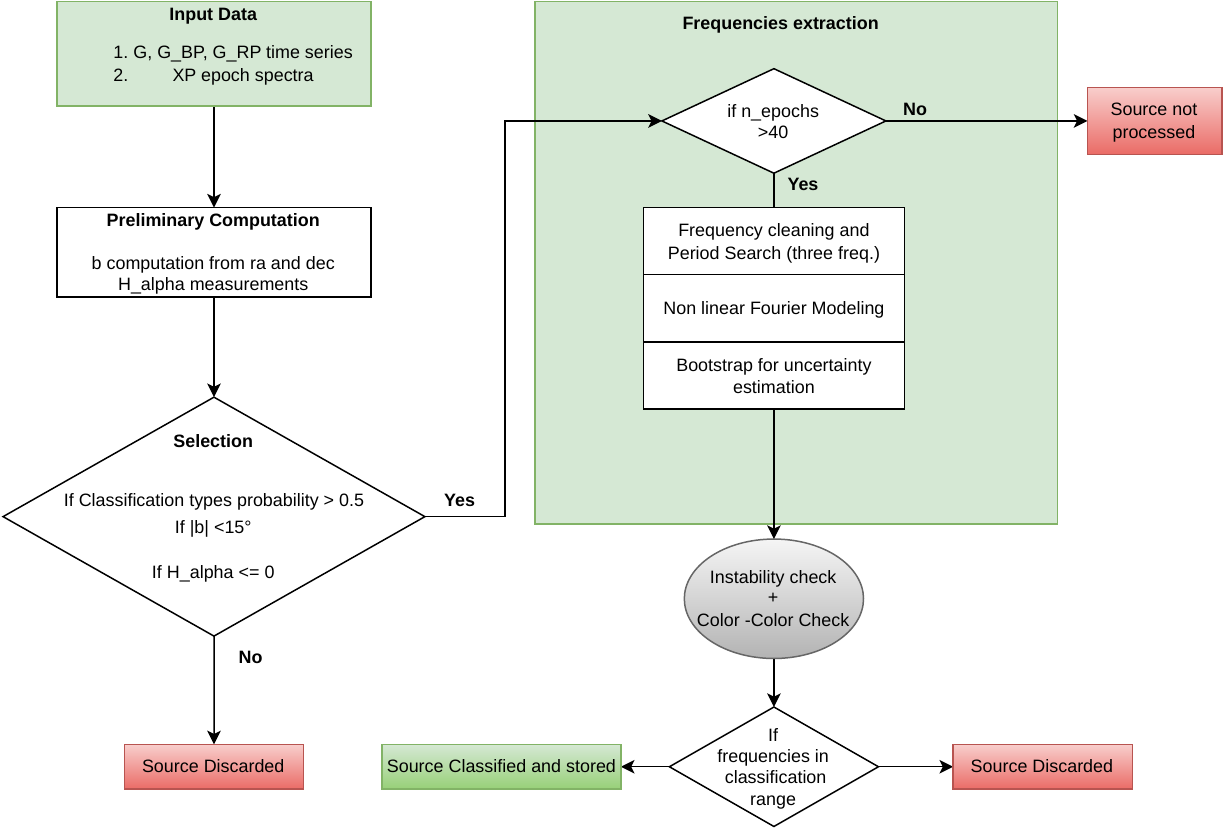}
\caption{Decomposition of the PMSOscillator Work Package (WP) pipeline.}
\label{fig:PMSFlowChart}
\end{figure*}

To classify targets as PMS $\delta$ Sct, $\gamma$ Dor, or hybrid stars, we developed a multi-stage pipeline. The overall architecture of this framework is illustrated in Fig.~\ref{fig:PMSFlowChart}.

The input data for the pipeline is based on the preliminary results of the classification pipelines (as detailed in Sect. \ref{sec:ApplicationPipeline}) and comprises the recomputed Field of View (FOV) time-series photometry in the G band, alongside the G$_BP$ and G$_RP$
bands, complemented by XP epoch spectra. Additionally, each target is characterized by its celestial coordinates (RA, Dec), various light curve statistical indicators, and atmospheric parameters -- specifically, effective temperature ($T_{\text{eff}}$) and surface gravity ($\log g$) -- derived from Gaia DR4.

A detailed description of the individual pipeline modules is provided in the following sections.

\subsection{Selection Method}

\begin{figure}[htbp]
    \centering
    \includegraphics[width=1\linewidth]{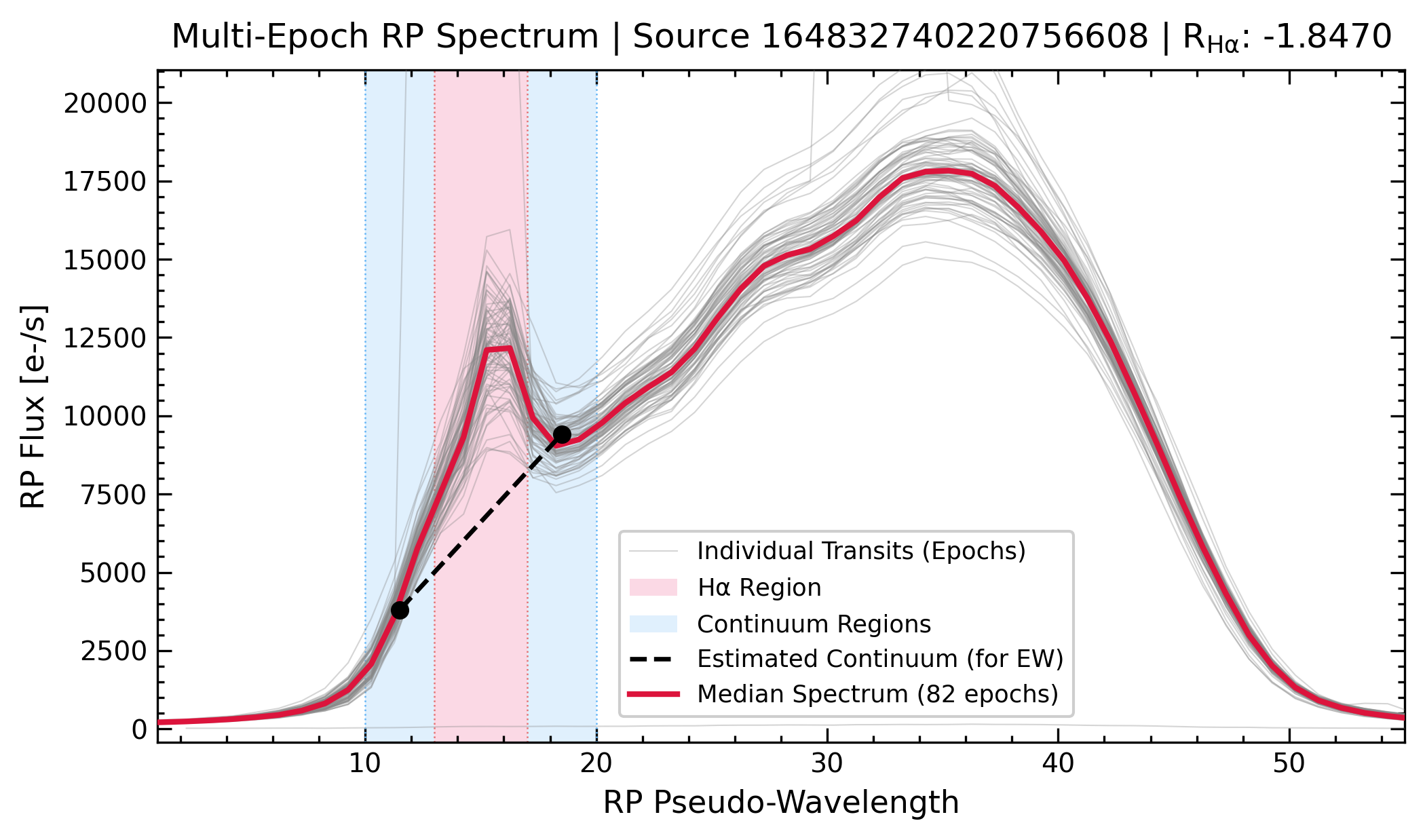}
    \caption{$H_\alpha$ measurement methodology. The inset highlights the pseudo-wavelength regions: the blue intervals define the continuum estimation windows, while the pink interval marks the integration region of the line flux. Individual epoch spectra are shown in grey, with the median spectrum highlighted in red.}
    \label{fig:Halpha}
\end{figure}

The selection stage filters the input sample through the following criteria:
\begin{itemize}
\item \textbf{Galactic Latitude Filter:} The Galactic latitude ($b$) is computed from the celestial coordinates (RA, Dec). Sources are retained only if they lie close to the Galactic plane, specifically within $|b| < 15^\circ$.
\item \textbf{$H_\alpha$ Emission Detection:} The $H_\alpha$ equivalent width (EW) is measured directly from the Gaia XP (BP/RP) epoch spectra \citep{DeAngeli2023}. These low-resolution spectrophotometric data are continuously acquired by the Blue and Red Photometers on board the \textit{Gaia} spacecraft, covering a wavelength range from approximately 330 to 1050~nm. The processing and calibration of the raw spectral epochs are entirely handled by the Gaia Data Processing and Analysis Consortium (DPAC) Coordination Unit 5 (CU5).
To extract the $H_\alpha$ information, we adopt a classical direct integration approach, deliberately avoiding a Gaussian fit of the spectral line profile. Following standard spectroscopic convention, negative EW values represent emission features, while positive values indicate absorption.
These measurements are performed in pseudo-wavelength space. Specifically, the $H_\alpha$ line signal is integrated over the pseudo-wavelength interval from 13 to 17 (corresponding to 616--665 nm). The local continuum is estimated from two adjacent, fixed windows: a left region spanning pseudo-wavelengths 10 to 13 (599--616 nm) and a right region from 17 to 20 (665--688 nm). 
An example of this measurement process, highlighting the defined regions, is shown in Figure~\ref{fig:Halpha}.
A known limitation of this approach is the reliance on blind fixed continuum regions. Depending on the overall shape of the individual spectrum, the continuum estimation can be highly inaccurate, which may occasionally result in false positives. However, our primary objective is not an absolute, high-precision quantification of the EW, but rather a robust qualitative separation to flag sources displaying $H_\alpha$ in emission (negative EW). Therefore, potential systematic uncertainties in the continuum do not critically compromise our selection logic. Furthermore, the impact of false positives is mitigated, as all flagged measurements are subsequently reviewed by eye during the validation of the results.\\ 
We stress that because H$\alpha$ emission can also originate from non-PMS sources (such as AGB or classical Be stars), this specific pipeline step is designed exclusively as a preliminary, inclusive flag. The inherent evolutionary ambiguities of the H$\alpha$ line are definitively resolved during the comprehensive sample selection (Sect. \ref{sec:ApplicationPipeline}), where contaminants are effectively filtered out by combining strict instability strip atmospheric boundaries with robust infrared excess requirements.
\end{itemize}

\subsection{Frequency Analysis Method}
Only sources with a well-sampled time-series -- specifically those with more than 40 epochs in the photometric bands (e.g., the G band) -- are processed through this module. This empirical threshold was established through preliminary validation tests to ensure sufficient phase coverage for a reliable frequency extraction while minimizing severe aliasing. Naturally, as dictated by the \textit{Gaia} scanning law, reaching this number of transits is highly dependent on the target's coordinates, inherently favoring regions with denser temporal sampling. In the final analyzed sample, the number of valid photometric epochs in the G band ranges from a minimum of 46 to a maximum of 180, with a median of 88 epochs per source. Observations typically occur in pairs separated by the satellite's successive field-of-view transits ($\sim$106.5 minutes), followed by larger gaps dictated by the scanning precession. The typical temporal baseline spans $\sim$ 1881.7 days, providing an excellent theoretical Rayleigh frequency resolution ($\Delta f \sim 1/\Delta T$) of $\sim$ 0.00053 d$^{-1}$. Furthermore,as demonstrated by \citet{1999A&AS..135....1E} for irregularly sampled time-series, the classical Nyquist limit does not strictly apply. The very short minimum time intervals between Gaia observations push the effective pseudo-Nyquist limit to much higher frequencies (typically 20-25$d^{-1}$), allowing our extraction pipeline to safely search for periodic signals up to a limit of $26d^{-1}$, albeit with the expected presence of complex aliasing structures.
For all eligible sources, we first apply a pre-whitening step to remove parasitic frequencies associated with the spacecraft's operational cycle (specifically $4\text{ d}^{-1}$ and its first six harmonics). Practically, this is executed by performing a linear least-squares fit to the original light curve, imposing these fixed instrumental frequencies. The resulting analytical model is then subtracted from the data to produce a clean residual time series. From these residuals, amplitude spectra (frequency versus amplitude) are computed using a least-squares algorithm to identify up to three dominant frequencies. The choice to halt the extraction at a maximum of three frequencies is an operational compromise mandated by the automated nature of the \textit{Gaia} DPAC environment. While complete asteroseismic modeling requires extracting all statistically significant modes, evaluating uncertainties via bootstrap resampling for an undefined, large number of frequencies across millions of sources would be computationally prohibitive and prone to near-infinite loops. Extracting up to three dominant modes guarantees sufficient information for an accurate broad classification (particularly for identifying Hybrid pulsators) while ensuring the computational stability of the pipeline.
A detected frequency is deemed statistically significant if its signal-to-noise ratio SNR$>$4, following the empirical criterion established by \citet{Breger1993}.
Once these frequencies are validated, we perform an initial linear least-squares fit of the light curve. By keeping the extracted frequencies fixed, we fit their sine and cosine components to analytically derive the corresponding preliminary amplitudes and phases. This preliminary step is performed independently for each of the available photometric bands (G, G$_{BP}$, and G$_{RP}$) to enable subsequent consistency checks across the different passbands.

Finally, this complete set of parameters (frequencies, amplitudes, and phases) is used as the initial guess to perform a global non-linear fit of a truncated Fourier series:

\begin{equation*}
m(t) = zp + \sum_{i=1}^{3} A_i \cos(2\pi f_i t + \phi_i)
\end{equation*}

To validate the significance of each frequency, we fit them iteratively, adding one component at a time up to a maximum of three. First, the dominant frequency is identified and fitted. Then, a second frequency is added to the model; it is retained only if it passes an F-test with a statistical significance level of 0.05 (corresponding to a 95\% confidence threshold). If accepted, all model parameters (frequencies, amplitudes, and phases) are simultaneously refined through a non-linear minimization process. The third frequency is evaluated following the exact same procedure, leading to a final global refinement of the three-component model if the F-test criteria are met. 

Once the optimal multi-frequency model is established, the uncertainties on the derived parameters (frequencies, amplitudes, and phases) are estimated using a robust bootstrap resampling technique, performed over 200 iterations.

Additionally, we compute a frequency consistency parameter to track whether a detected frequency is consistent (within 1\%) across the different photometric bands. This control parameter ranges from 1 (frequency detected in only one band) to 9 (all three frequencies consistently detected across all three bands). 

This metric serves as a crucial tool for evaluating the reliability of the extracted frequencies. During the subsequent validation phase, it provides a quantitative basis for filtering the stellar sample according to the desired confidence level. Depending on the scientific requirements, this parameter allows us to strictly select robust candidates exhibiting consistent frequencies across all available photometric bands, or to apply a more relaxed criterion requiring consistency in at least two bands. Ultimately, it acts as a primary indicator of both the overall quality and the physical robustness of the detected frequencies.\\ 
Given that our selection criteria actively favor PMS stars with H$_\alpha$ emission, many targets have circumstellar disks that can induce irregular variability (e.g., via variable accretion or transient obscuration). Our algorithm naturally mitigates these effects in two ways. First, our frequency extraction is strictly confined to the 0.1-26.0 $d^{-1}$ range, effectively filtering out the long-term stochastic modulations typical of disk phenomena. Second, any residual transient variations lack the phase coherence required to be fitted as stable periodic signals over the multi-year \textit{Gaia} baseline. Instead, they contribute to the residual noise floor, and genuine pulsation modes are only retained if they rise significantly above this noise, satisfying our strict SNR requirements.

\subsection{Classification Method}
In the classification stage, sources are categorized into three physical classes based on their dominant detected frequencies ($f$):
\begin{enumerate}
\item \textbf{$\delta$ Sct}: if the active frequencies lie in the range $5 < f < 80\text{ d}^{-1}$.
\item \textbf{$\gamma$ Dor}: if the active frequencies lie in the range $0.25 < f < 5\text{ d}^{-1}$.
\item \textbf{Hybrid}: if frequencies are simultaneously detected in both the $0.25 < f < 5\text{ d}^{-1}$ and $5 < f < 80\text{ d}^{-1}$ regimes.
\end{enumerate}
It is important to note a fundamental physical ambiguity inherent to automated photometric classifications in the low-frequency regime. For targets classified as $\gamma$ Dor or Hybrid candidates, the algorithm detects periodic signals in the 0.25-5 $d^{-1}$ 
range. However, relying on a maximum of three extracted frequencies, it is generally not possible to unambiguously disentangle genuine $\gamma$ Doradus g-mode pulsations from rotational modulation caused by starspots, which are extremely common in active young stars. While our strict phase-coherence and multi-band consistency requirements successfully filter out irregular, stochastic disk variability, the strict separation between stable rotational modulation and low-frequency pulsations requires continuous high-cadence photometry (to resolve g-mode period spacing patterns) or high-resolution spectroscopy. Consequently, the assigned variability tags should be interpreted as operational classifications, and the targets are appropriately designated as oscillator \textit{candidates} awaiting further physical confirmation.
\subsection{Post-Processing and Output}
Sources characterized by $H_\alpha$ in emission, located within the Galactic disk ($|b| < 15^\circ$), and having more than 40 epochs are further filtered using their atmospheric parameters ($T_{\text{eff}}$ and $\log g$). 

Although this step was conceptually part of the selection workflow, it was intentionally executed as a post-processing filtering stage after the main pipeline run. This operational choice was motivated by data availability: during the execution of the main pipeline, the updated and more precise \textit{Gaia} DR4 atmospheric parameters from Coordination Unit 8 (CU8) were not yet available in the DPAC database, leaving only the older \textit{Gaia} DR3 values. Applying a strict filter in $\log g$ and $T_{\text{eff}}$ at that stage using DR3 data would have been irreversible, permanently discarding genuine target stars that were subsequently refined into the correct parameter boundaries by the higher-precision DR4 measurements. Therefore, we deliberately disabled the automated atmospheric filtering in the main run, postponing it until the updated \textit{Gaia} DR4 CU8 measurements \citep[e.g.,][and DPAC DR4 documentation in prep.]{Creevey2023} became available. This allowed us to maximize the completeness and purity of our final selected sample. 

The astrophysical parameters provided by Gaia CU8 were retrieved from three specific DPAC tables: 
\texttt{ap\_xp}, which contains the effective temperature ($T_{\text{eff}}$) and surface gravity ($\log g$) values derived photometrically via the GSP-Phot pipeline, \texttt{ap\_rvs}, which contains the effective temperature ($T_{\text{eff}}$) and surface gravity ($\log g$) values derived spectroscopically via the GSP-Spec pipeline, and \texttt{ap\_emission}, which includes classification probabilities for active emitter classes (such as T Tauri, Herbig Ae/Be, and classical Be stars). 

For a fraction of the analyzed sample, updated DR4 atmospheric parameters were unavailable in the dataset provided during the execution of our pipeline. In these instances, \textit{Gaia} DR3 values were used as a fallback. While DR4 parameters benefit from updated calibrations, DR3 measurements provide a sufficiently robust baseline atmospheric characterization for our initial filtering purposes. This operational choice ensured that a significant number of potentially genuine candidates were not prematurely excluded simply due to the unavailability of their updated parameters.

The final sample was restricted to stars satisfying:
\begin{itemize}
\item $1 < \log g < 4.5$
\item $5400\text{ K} < T_{\text{eff}} < 8400\text{ K}$
\end{itemize}
The catalog output provides the following parameters for each source: the number of retrieved frequencies (3), the three principal frequencies ($f_i$) along with their amplitudes ($A_i$), phases ($\phi_i$), and respective uncertainties refined via non-linear fitting in the $G$ band, the SNR of the three principal frequencies, and the variability classification tag (\textit{$\delta$~Sct}, \textit{$\gamma$~Dor}, or \textit{Hybrid}). Additionally, the pipeline computes several internal parameters not published in the official release, specifically: a membership flag (set to 1 if the source has $> 40$ epochs and is classified into one of the three active PMS classes, and 0 otherwise), a frequency consistency parameter (ranging from 1 to 9), and the $H_\alpha$ EW and its corresponding uncertainty, calculated both as the median of the values from the single-epoch XP spectra and directly from the mean co-added XP spectrum.

\section{Sample Selection and Quality Criteria}
\label{sec:ApplicationPipeline}
\begin{figure*}
    \centering
    \includegraphics[width=1\linewidth]{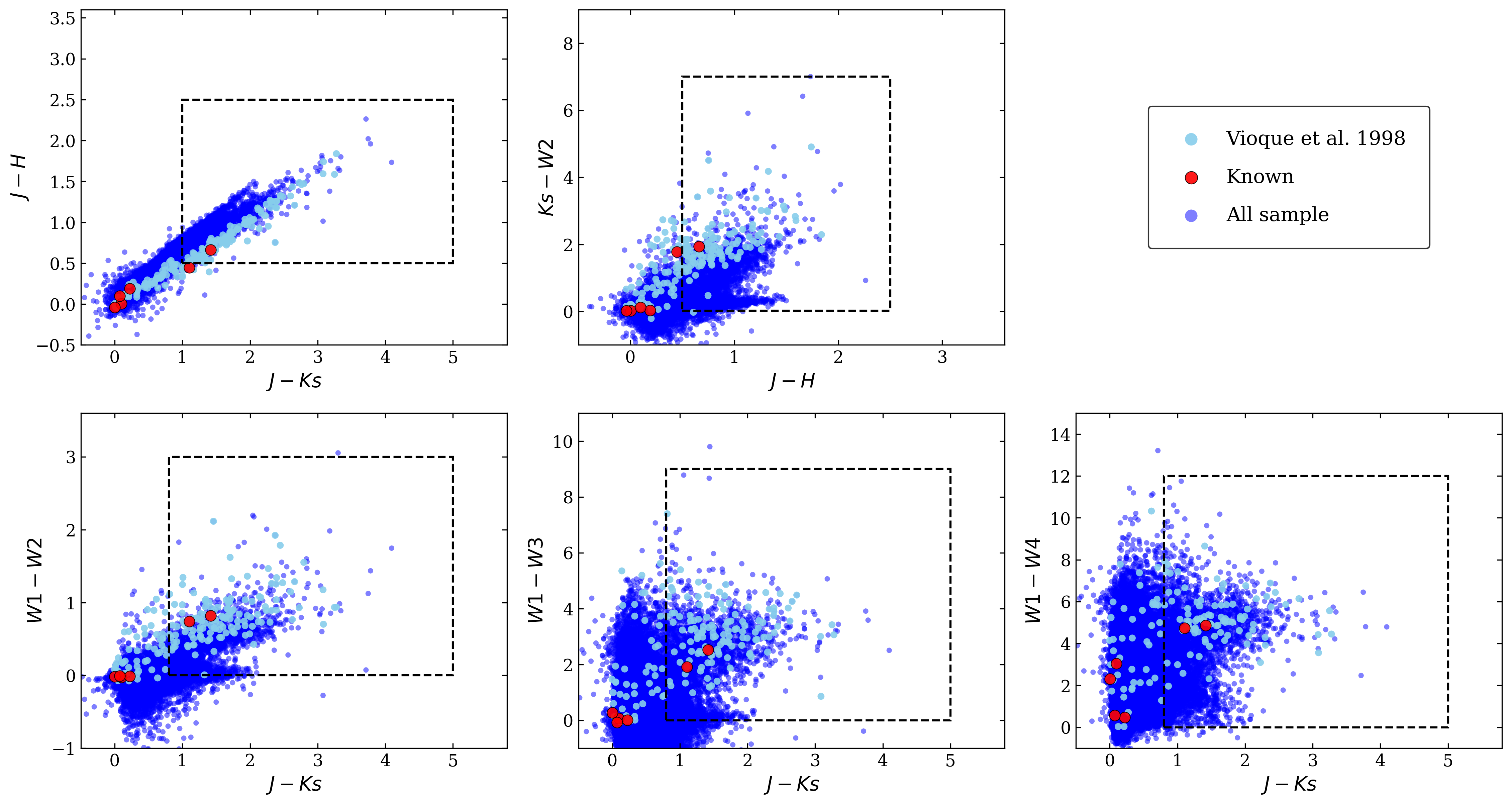}
    \caption{Color-color planes for  2MASS, ALLWISE and UnWISE selections. Near- and mid-infrared color-color diagrams (2MASS, AllWISE and UnWISE) used for the selection of YSO candidates. Gray, light blue, and red symbols represent the entire sample, the reference PMS sample from \citet{Vioque2018}, and the 10 well-known literature YSO sources manually included in our analysis, respectively.}
    \label{fig:colorsColors}
\end{figure*}

As input for the selection method, we retrieved all sources assigned by the Classification pipeline \citep{Rimoldini2023,DR4-DPACP-258} to the following \texttt{best\_class} categories: \texttt{DSCT\_SXPHE}, \texttt{GDOR}, or \texttt{YSO}, with a class probability greater than or equal to 0.5. This resulted in an initial sample of approximately 3 million sources for processing by our internal selection algorithms. 
To isolate genuine young pulsators with high-quality data, we filtered the initial sample by simultaneously applying the following stringent constraints:
\begin{itemize}
\item \textbf{Observational limits:} Sources must have a time-series baseline of more than 40 epochs, a Galactic latitude within $|b| < 15^\circ$, and a magnitude limit of $G \leq 17$ mag.
\item \textbf{Astrophysical parameters:} Targets must fall within the theoretical instability strip, requiring $1<\log g<4.5$ and $5400\,\text{K} < T_{\text{eff}} < 8400\,\text{K}$, using updated \textit{Gaia} DR4 CU8 parameters (or DR3 fallback values when unavailable). We note that the DR3 fallback parameters were derived exclusively from photometric calibrations (via the GSP-Phot pipeline). As discussed later in Sect.~5.2.1, photometric parameters for PMS stars are highly susceptible to circumstellar reddening, which can make the sources appear artificially cooler. To mitigate this unreliability and prevent the inclusion of spurious field stars, any candidate relying on DR3 parameters was strictly required to demonstrate spatial compatibility with known star-forming regions (Table~\ref{tab:sfr_b15}), in addition to passing the strict H$_\alpha$ and infrared excess filters. The reference list of these prominent star-forming complexes was compiled from standard literature \citep[e.g.,][]{2008hsf1.book.....R,2008hsf2.book.....R}, with empirically defined angular search radii to account for the extended structure of the clouds. Specifically, spatial compatibility was implemented by requiring the source to fall within the extended angular boundaries (`Wide' radius) of a region. Furthermore, to ensure true physical association rather than just line-of-sight projection, we enforced a strict astrometric check: the geometric distance of the target (derived from its \textit{Gaia} DR4 parallax) had to match the nominal distance of the host region within either a $3\sigma$ parallax uncertainty or a 20\% fractional tolerance (accounting for the 3D depth of the molecular clouds). The detailed results of this astrometric validation, including all-sky maps, distance distributions, and the full list of compatible sources, are presented in Appendix~\ref{sec:appendix_B}.
\item \textbf{Data quality and variability:} We enforced a conservative variability classification probability > 0.6. While an initial threshold of 0.5 ensured that a target had at least a 50\% chance of belonging to the assigned class, the probability distribution of the preliminary candidates is highly skewed. Due to the physical degeneracies between different types of variable stars, the vast majority of sources cluster just above this 50\% mark, representing ambiguous or borderline classifications. By raising this threshold to 0.6, we conservatively discard this highly populated bin of uncertain targets (which naturally reduces the intermediate sample size by roughly two-thirds) to strictly isolate high-confidence candidates. Furthermore, we required that the primary pulsation frequency ($f_1$) has a Signal-to-Noise Ratio (SNR) >12. The extracted frequencies were required to be detected consistently in all three \textit{Gaia} photometric bands ($G$, $G_{BP}$, $G_{RP}$). Additionally, to eliminate spacecraft artifacts, all stars that exhibit frequencies within 0.02 $d^{-1}$ from 4 $d^{-1}$ scanning law (or its harmonics) were discarded.
\item \textbf{Youth indicators:} A meticulous visual inspection of single-epoch and mean XP spectra was conducted to confirm the presence of robust $H_\alpha$ emission (or a filled-in profile).
\item \textbf{Infrared excess:} Position within the instability strip alone does not guarantee the youthful nature of a candidate, as older, evolved stars can occupy the same region of the Hertzsprung-Russell diagram. To unambiguously identify YSOs, diagnostics of infrared (IR) excess arising from circumstellar disks are strictly required. Consequently, complementary photometry from external surveys must be integrated into the analysis.\\
To detect this circumstellar IR emission, the initial sample was cross-matched with the 2MASS \citep{Skrutskie2006}, ALLWISE \citep{Wright2010, Cutri2013}, and unWISE \citep{Schlafly2019} catalogs. The specific color-color selection criteria are illustrated in Fig.~\ref{fig:colorsColors}. The $(J - H)$ vs. $(J - K_s)$ diagram allows for the identification of sources departing from the main sequence due to circumstellar dust reddening \citep[see e.g.,][]{1997AJ....114..288M}. Similarly, the $(K_s - W2)$ color serves as a clear indicator of IR excess \citep[as demonstrated by, e.g.,][]{2012ApJ...744..130K, 2014ApJ...791..131K}; while non-emitting stellar photospheres typically exhibit $(K_s - W2) \simeq 0$. Generally, a larger $(K_s - W2)$ index correlates with an earlier, more embedded evolutionary stage.\\
The $(W1 - W3)$ and $(W1 - W4)$ colors were implemented using an ``OR'' logic \citep[following well-established YSO selection criteria, e.g.,][]{2014ApJ...791..131K}. For several sources, the $(W1 - W3)$ index is negative, which is atypical for young objects that usually show values $\gtrsim 0$. However, these same sources often exhibit $(W1 - W4) > 0$\,mag, indicating weak IR emission emerging only at longer wavelengths. Consequently, we combined the information from both planes. To pass the ALLWISE selection criteria, a star must simultaneously fall within the $(J - H)$ vs. $(J - K_s)$ and $(K_s - W2)$ vs. $(J - H)$ loci, while additionally satisfying either the $(J - K_s)$ vs. $(W1 - W3)$ or the $(J - K_s)$ vs. $(W1 - W4)$ selection.
For stars lacking ALLWISE measurements, we utilized UnWISE data combined with 2MASS photometry. For this subsample, the selection relies on the 2MASS color-color plane in combination with either the $(K_s - W2)$ vs. $(J - H)$ or the $(W1 - W2)$ vs. $(J - K_s)$ diagrams. To minimize contamination from spurious matches or evolved stars, our boundaries were chosen to be well-separated from main-sequence values and significantly more conservative than the color ranges spanned by known pre-main sequence stars or literature catalogs of young objects, such as the one by \citet{Vioque2018}. The complete set of color cuts used to identify the population with IR excess is summarized in Table~\ref{table:color}.
\end{itemize}

\begin{table}[t]
\centering
\caption{Photometric boundaries defining the selection loci for stars with IR excess.}
\label{table:color}
\begin{tabular}{cc}
\hline
\hline
Color Index & Selection Range [mag] \\
\hline
$(J-H)$   & $0.5 - 2.5$ \\
$(J-K_s)$   & $1.0 - 5.0$ \\
$(K_s-W2)$  & $0.02 - 6.50$ \\
$(W1-W2)$ & $0.1 - 3.0$ \\
$(W1-W3)$ & $0.1 - 9.0$ \\
$(W1-W4)$ & $0.1 - 12.0$ \\
\hline
\end{tabular}
\end{table}

\begin{table}[htbp]
    \centering
    \caption{Star Forming Regions with $|b| < 15^\circ$}
    \label{tab:sfr_b15}
    \resizebox{\columnwidth}{!}{
        \begin{tabular}{l c c c c c c}
        \hline\hline
        Region & RA ($^\circ$) & Dec ($^\circ$) & $l$ ($^\circ$) & $b$ ($^\circ$) & Tight ($^\circ$) & Wide ($^\circ$) \\
        \hline
        Taurus-Auriga & 69.0 & 25.0 & 174.1 & -14.9 & 4.0 & 10.0 \\
        Chamaeleon & 178.0 & -77.0 & 299.5 & -14.5 & 2.5 & 5.5 \\
        Serpens/Aquila & 277.5 & 1.0 & 31.4 & 5.2 & 2.0 & 5.0 \\
        Cygnus X & 305.0 & 40.0 & 77.7 & 2.1 & 4.0 & 12.0 \\
        Vela Ridge & 135.0 & -45.0 & 266.1 & 0.7 & 3.0 & 9.0 \\
        NGC 2264 (Cone) & 100.2 & 9.9 & 202.9 & 2.2 & 1.0 & 2.5 \\
        Monoceros R2 & 91.9 & -6.4 & 213.7 & -12.6 & 0.8 & 2.0 \\
        Eagle Nebula (M16) & 274.7 & -13.8 & 17.0 & 0.8 & 0.5 & 1.5 \\
        Lagoon (M8) & 270.9 & -24.4 & 5.9 & -1.2 & 0.7 & 2.0 \\
        Pipe Nebula & 257.0 & -27.0 & 357.0 & 8.0 & 1.0 & 3.5 \\
        LDN 1622 & 87.2 & 1.8 & 204.0 & -13.0 & 0.3 & 1.0 \\
        Gum 31 (Eta Car) & 161.0 & -59.7 & 287.5 & -0.7 & 0.5 & 2.0 \\
        RCW 36 & 135.3 & -43.7 & 265.3 & 1.7 & 0.3 & 1.2 \\
        \hline
        \end{tabular}%
    }
\end{table}


\section{The Final Sample Compilation}
\label{sec:OfficialCatalog}
Applying the strict, multi-layered filtering procedure described in the previous section yields a highly reliable sample of PMS oscillator candidates. This dataset was supplemented by 9 manually included targets to ensure the completeness and diagnostic value of our sample. Eight of these are well-established PMS oscillators from the literature. Despite failing some of our strictest automated infrared color cuts, their nature as young pulsators is widely confirmed, warranting their manual re-integration. The ninth target (\textit{Gaia} DR4 2209766862845871104) is a previously uncatalogued source, expressly rescued because it only marginally fails the theoretical instability strip temperature criterion, being otherwise characterized by an exceptionally strong H$_\alpha$ emission profile. The complete list of these 9 manually added targets, along with their specific reasons for automated exclusion, is detailed in Table~\ref{tab:manual_targets}. For completeness, the table also includes two widely known literature sources that successfully passed our automated selection independently.

\begin{table*}[!htbp]
    \caption{List of the 9 manually included PMS candidates, including their literature references and the specific algorithmic selection criteria they failed. The table is complemented by two sources known in literature that successfully passed the automated selection.}
    \label{tab:manual_targets}
    \centering
    \begin{tabular}{l l l c}
    \hline
    \hline
    Target Name / \textit{Gaia} DR4 ID & Simbad Name& Reference & Exclusion Reason \\
    \hline
    3131327069149922944 & HD 258859 -- Emission-line Star & \citet{Zwintz2014} & 1 \\
    3326796867649796352 & HD 261230 -- Star& \citet{Zwintz2014} & 1 \\
    3326895273940119680 & V* V589 Mon -- delta Sct Variable& \citet{Zwintz2014} & 1 \\
    4065974380116009472 & NGC 6530 53& \citet{Zwintz2006} & 2\\
    4066024407886273024 & NGC 6530 13 -- Orion Variable&\citet{Zwintz2006} & 1 \\
    4066069625299908352 & NGC 6530 159 -- Orion Variable&\citet{Zwintz2006} & 1 \\
    4066117320945801600 &NGC 6530 57 -- Orion Variable& \citet{Zwintz2006} & 1 \\
    5997064935667762944 &HD 144277 -- delta Sct Variable& \citet{Zwintz2011} & 1 \\
    2209766862845871104 & EM* LkHA 259 -- Herbig Ae/Be Star&This work & 3 \\
    \hline
    3219190589510786176 &V* V351 Ori -- Herbig Ae/Be Star& \citet{Marconi2000}& --\\
    3417062653416093184 & HD 36112 -- Herbig Ae/Be Star & \citet{DiazFraile2014}& --\\
    \hline
    \end{tabular}
    \tablefoot{1: Failed strict IR color boundaries; 2: Failed strict IR color and Instability Strip boundaries;  3: Marginally failed $T_{\text{eff}}$ limits but strong H$_\alpha$.}
\end{table*}

\begin{figure*}
    \centering
    \includegraphics[width=\textwidth]{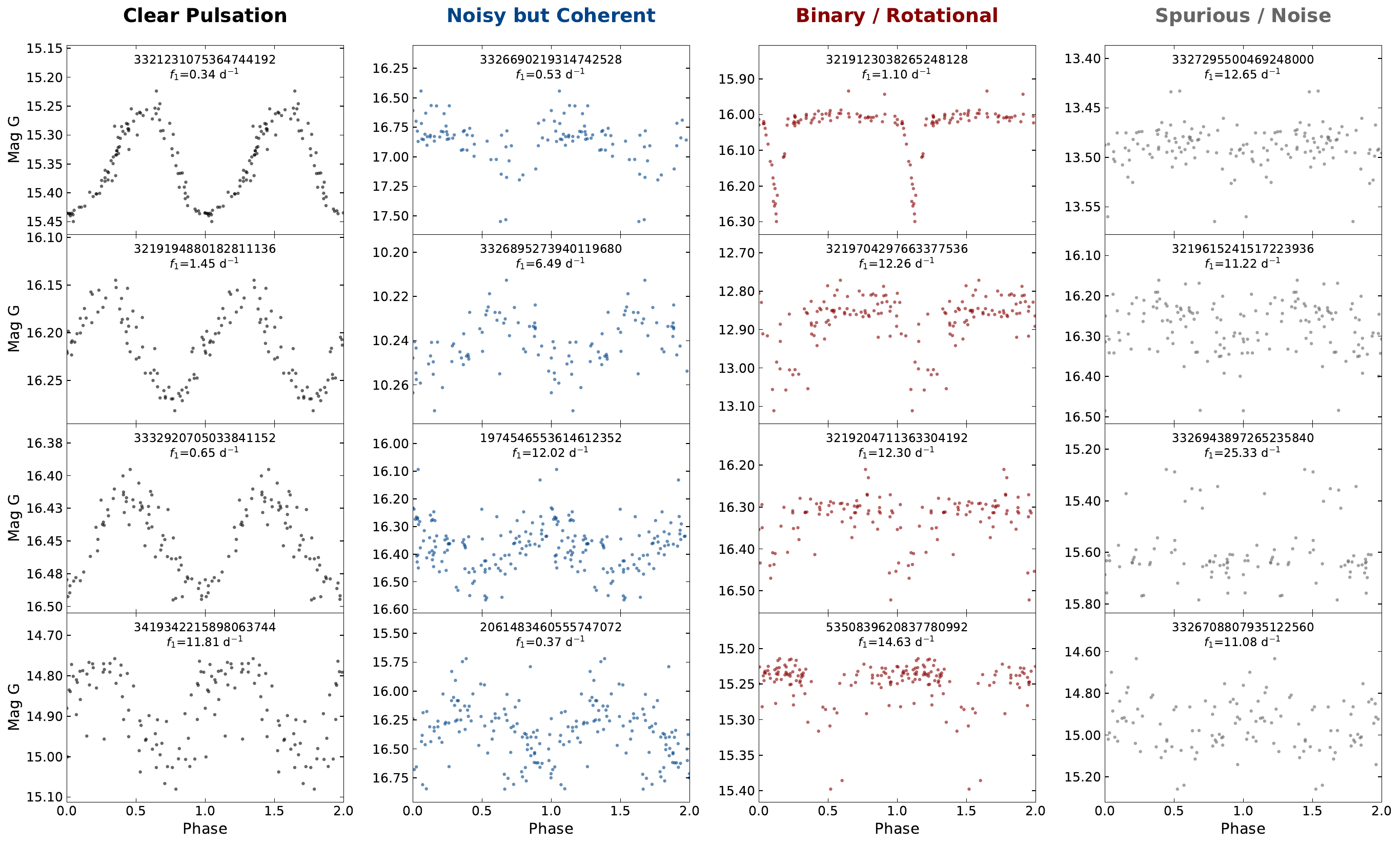}
    \caption{Taxonomy of the \textit{Gaia} variability classes defined through visual inspection of the phase-folded light curves. The panels show representative examples for each of the four assigned quality classes, folded on their dominant extracted frequency ($f_1$). From left to right: Class 1 (clean periodicity), Class 2 (noisy but coherent modulation), Class 3 (suspected eclipsing binaries or rotational modulation), and Class 4 (incoherent/spurious detections). This classification is provided for all sources in the final catalog via the \texttt{Folded\_LC\_Class}. Note that the data plotted here are shown without outlier rejection. The light curves processed internally by the pipeline undergo automated filtering steps on the fly that cannot be exactly reproduced in this \textit{a posteriori} visualization.} 
    \label{fig:taxonomy_classes}
\end{figure*}

It is important to note for prospective users that our comprehensive dataset is larger than the sample currently available through a simple query of the official \textit{Gaia} DR4 archive. This difference is purely operational and driven by the strict publication deadlines of the \textit{Gaia} DR4 schedule. A cornerstone of our selection methodology is the rigorous manual visual inspection of both the spectra and the phase-folded light curves. This step is crucial not only to ensure the utmost purity of the sample, but also because \textit{Gaia}'s sparse sampling makes raw amplitude spectra highly susceptible to the spectral window function and severe aliasing.
At the time of the \textit{Gaia} DR4 database closure, this time-intensive manual validation had been completed for a core subset of targets. To avoid compromising the reliability of the official release by including unverified candidates, we conservatively limited the \texttt{vari\_pms\_oscillator} table to these fully inspected sources, resulting in a published core of 323 targets (314 pipeline-selected candidates plus the 9 externally supplemented sources). 
Following the official release deadline, we completed the visual inspection for the remainder of the preliminary candidates. This post-release validation successfully recovered an additional 240 genuine targets. We emphasize that there is no physical, statistical, or methodological difference between the 323 officially released sources and the 240 additional targets; the separation is entirely due to the mission's data ingestion cutoff date. To provide the scientific community with the most complete and robust dataset, this paper unifies both subsets into a single master catalog of 563 candidates, which serves as the foundation for all subsequent physical validations. Throughout the data tables in the Appendices, these two subsets are explicitly distinguished using the labels \textit{Primary\_Gaia\_Query} and \textit{Extended\_Sample}.
To comprehensively evaluate the purity of this entire 563-source catalog and flag potentially spurious frequency extractions, the visual inspection of the \textit{Gaia} light curves—phase-folded on the dominant extracted frequency ($f_1$)—was utilized to establish a four-tier taxonomy (Fig.~\ref{fig:taxonomy_classes}):
\begin{itemize}
    \item \textbf{Class 1 (Clean periodicity, 12\%):} Highly coherent folded light curves showing a clear, undisputed pulsational signal.
    \item \textbf{Class 2 (Noisy but coherent, 53\%):} Dispersed but visually unmistakable coherent periodic modulation, typically due to lower intrinsic amplitudes or instrumental noise.
    \item \textbf{Class 3 (Binary/Rotational, 8\%):} Geometric variability, such as primary/secondary eclipses or highly asymmetric spot modulation.
    \item \textbf{Class 4 (Spurious/Noise, 27\%):} Incoherent folded light curves, representing stochastic noise or window-function artifacts.
\end{itemize}

This manual validation confirms that a solid majority (65\%) of our final sample (Classes 1 and 2) consists of highly robust PMS oscillator candidates exhibiting genuine periodic variability. To maximize the utility of our results for future studies, we have appended a \texttt{Folded\_LC\_Class} to the final published catalog, assigning the corresponding integer (1 to 4) from our taxonomic validation to each of the 563 sources.\\ 
While precise asteroseismic modeling will inevitably require dedicated high-cadence follow-up photometry, users are highly encouraged to prioritize targets with flags 1 and 2, whose physical candidacy as pulsators is robustly confirmed by our visual inspection. Furthermore, as we will demonstrate in Sect.~\ref{sec:tess_comparison} through a direct comparison with high-cadence \textit{TESS} observations, the \textit{Gaia} pipeline successfully locks onto the genuine dominant pulsational frequencies for these robust candidates despite the inherent sampling limitations.

\section{Validation Strategy and Quality Grading Scheme}
\label{sec:validation}

As detailed in the previous sections, our initial selection criteria were intentionally permissive to prevent the inadvertent exclusion of promising candidates. Because we deliberately cast a wide net, the resulting unified sample of 563 sources is naturally heterogeneous; not all targets possess the same probability of being genuine PMS oscillators. 
Therefore, the subsequent steps of our analysis are complementary tools designed to gather independent observational and physical ``clues'' regarding the evolutionary status of each target. Our ultimate goal is to combine all these clues into a single, comprehensive metric to rank the reliability of each candidate, allowing us to stratify this broad sample into distinct confidence tiers.

\subsection{Empirical Photometric Grading (Types and Groups)}
\label{sec:empirical grading}
To begin this validation process, we first implemented a robust, two-tiered empirical grading scheme. This approach is designed to explicitly disentangle the spectral confirmations of the sources, designated as ``Types'', from their
photometric and variability properties, designated as ``Groups'' (see table \ref{tab:criteria_final}).

The physical nature of each candidate is initially captured by its assigned Type (A, B, or C). 
Type A sources represent the most secure sample, possessing spectral validation from the \textit{Gaia} CU8 module (satisfying \texttt{classprob\_espels\_ttauristar} $> 0.5$ or \texttt{classprob\_espels\_herbigstar} $> 0.4$ in the \texttt{ap\_emission} table, which provide the classification probabilities for T~Tauri and Herbig~Ae/Be stars, respectively).

Type B sources are those lacking a CU8 validation but exhibiting robust H$\alpha$ emission. Finally, Type C sources lack both CU8 confirmation and reliable H$_\alpha$ emission features. For all these physical types (A, B, and C), the presence of H$_\alpha$ either in emission or as a filled-in absorption profile is firmly established via visual inspection of the spectra -- beyond the automated pipeline measurements -- ensuring that no net H$_\alpha$ absorption is present.

Concurrently, sources are assigned to a photometric Group (Gold, Silver, or Bronze) through a cascading filtering process. This step evaluates the infrared excess, parameterized by the $K_s-W2$ color index, alongside the light-curve variability probability derived from \textit{Gaia} CU7 (defined as the maximum probability among the YSO, $\delta$ Sct, and $\gamma$ Dor classes\textbf{)}. The Gold group represents the highest-confidence sample, strictly requiring a highly red color ($K_s-W2 > 1.5$), a Type A physical designation, and a CU7 probability $> 0.9$. 

Sources failing these stringent criteria automatically cascade to the Silver group evaluation, which requires $K_s-W2 > 1.0$ and a CU7 probability $> 0.8$, accommodating all physical Types (A, B, and C). Candidates that do not meet the Silver thresholds cascade further into the Bronze group, which acts as a dynamic repository for all remaining sources that satisfy a minimum CU7 variability probability of $> 0.6$. Any source falling below this final threshold is ultimately discarded from the graded sample (see Table \ref{tab:criteria_final}).

\begin{table*}[]
    \caption{Criteria for grading the sources in the catalog. The physical characteristics define the class Type (A, B, or C) based on CU8 and H$\alpha$ information. The photometric properties (color and CU7) define the confidence Group. See text for further details.}
    \label{tab:criteria_final}
    \centering
    \resizebox{\textwidth}{!}{
    \begin{tabular}{l c c c c c}
    \hline
    \hline
         Group (n\_Off.+n\_New) & IS & CU7 Probabilities\tablefootmark{a} & Color Selection & CU8 Probabilities & H$\alpha$ Condition \\
    \hline     
         Gold (28+7)     & DR4 & $>0.9$ & $(K_s-W2) > 1.5$ & Yes & Optional\tablefootmark{b} \\
         \hline
         Silver A (66+20) & DR4-DR3+StellarR & $>0.8$ & $(K_s-W2) > 1.0$\tablefootmark{c} & Yes & Optional\tablefootmark{b} \\
         Silver B (7+56)  & DR4-DR3+StellarR & $>0.8$ & $(K_s-W2) > 1.0$\tablefootmark{c} & No & H$\alpha$ ok \\
         Silver C (5+0)  & DR4-DR3+StellarR & $>0.8$ & $(K_s-W2) > 1.0$\tablefootmark{c} & No & other \\
         \hline
         Bronze A (44+19) & DR3+StellarR & $>0.6$ & $(K_s-W2) >0.02$\tablefootmark{d} & Yes & Optional\tablefootmark{b} \\
         Bronze B (13 +138) & DR3+StellarR & $>0.6$ & $(K_s-W2) >0.02$\tablefootmark{d} & No  & H$\alpha$ ok \\
         Bronze C (149+0)& DR3+StellarR & $>0.6$ & $(K_s-W2) >0.02$\tablefootmark{d} & No  & other \\
    \hline
    \end{tabular}
    }
    \tablefoot{
        \tablefoottext{a}{Evaluates the maximum among the YSO, $\delta$ Sct, and PMS probabilities (\texttt{cls\_yso\_1vsrest\_prob}, \texttt{cls\_dsct\_prob}, \texttt{cls\_puls\_pms\_prob}).}
        \tablefoottext{b}{For Type A sources, CU8 confirmation is sufficient; the H$\alpha$ condition is considered a plus.}
        \tablefoottext{c}{Includes sources with $(K_s-W2) > 1.5$ that do not meet the strict CU7 $> 0.9$ requirement for the Gold group.}
        \tablefoottext{d}{Collects all remaining sources that do not fulfill the criteria for Gold or Silver groups (due to color or insufficient CU7 probability), provided they meet the minimum CU7 $> 0.6$ threshold.}
    }
\end{table*}


\subsection{Physical Validation: SED Analysis and Evolutionary Status}
\label{sec:physical_validation}

Having established the initial empirical reliability of our candidates through the grading scheme, we now seek independent physical confirmation of their PMS nature. To gather these crucial final clues for our ultimate confidence metric, we performed a detailed physical analysis of their SEDs by combining photometry from the optical to the mid-infrared (MIR) regime. The baseline photometry includes data from \textit{Gaia} DR4 ($G, G_{BP}, G_{RP}$), 2MASS ($J, H, K_s$), and AllWISE ($W1, W2, W3, W4$) for the entire sample of 563 sources.

We intentionally avoided incorporating additional regional or secondary photometric surveys \citep[e.g., Pan-STARRS, SkyMapper, or UKIDSS;][]{Chambers2016, Wolf2018, Lawrence2007} to maintain the highest possible degree of data homogeneity. While PMS stars display different types of variability acting on different timescales, the specific photometric amplitudes of their pulsational modes are often relatively small. Merging non-simultaneous observations from disparate instruments introduces cross-calibration offsets and epoch-dependent scatter that can act as artificial noise, particularly when compared to the highly homogeneous, multi-epoch averaged \textit{Gaia} photometry.

By restricting our inputs to a strictly well-calibrated and globally homogeneous set of master catalogs, we prevented such systematic artifacts from distorting the SED profiles. This conservative approach preserves the intrinsic shape of the SEDs, thereby maximizing the convergence efficiency and the reliability of the physical parameters extraction for the two distinct and complementary software approaches we adopted:

\begin{enumerate}
    \item \textbf{VOSA} \citep[Virtual Observatory SED Analyzer][]{Bayo2008} is used to directly integrate the broad-band photometry and accurately compute the bolometric luminosities ($L_{\rm bol}$). This is essential to correctly place the stars on the Hertzsprung-Russell (HR) diagram and verify their evolutionary status above the Zero-Age Main Sequence.
    \item \textbf{sedfitter} \citep{Robitaille2017} is used subsequently to perform rigorous physical radiative transfer modeling using specific grids of young stellar environments. This tool allows us to unravel the exact geometry of the circumstellar material and physically categorize the sources (e.g., distinguishing between the evolutionary Class I, II, and III stages; \citealt{Lada1987}).
\end{enumerate}
\subsubsection{Bolometric Luminosities via VOSA and the HR Diagram}
\label{subsec:vosa_methods}

While radiative transfer grid models (such as those used later in Sect.~\ref{sec:sed_modeling}) technically provide the fundamental parameters of the central source, they suffer from severe degeneracies between the stellar properties and the circumstellar dust geometry. To bypass this limitation and obtain a robust, model-independent estimation of the stellar luminosity, we employed VOSA to perform a direct numerical integration of the observed SED.

This is achieved through the integration of the compiled multi-wavelength photometric fluxes---from the optical to the MIR, as outlined above--and completing the integration by fitting theoretical stellar atmosphere models \citep[ATLAS9][]{Kurucz1993} to anchor the unobserved ultraviolet and far-infrared regions. For each source, individual trigonometric distances were derived by directly inverting the \textit{Gaia} DR4 geometric parallaxes (i.e., $d=1000/\varpi$, with $\varpi$ in mas). To account for interstellar and circumstellar extinction, we provided VOSA with the visual extinction $A_V$. This was computed by converting the \textit{Gaia} DR4 $A_G$ extinction estimates (the \texttt{ag\_gspphot} parameter in \texttt{ap\_xp} table), using a standard nominal coefficient for the \textit{Gaia} photometric system \citep[i.e., $A_G/A_V \approx 0.83$;][]{Wang2019, Creevey2023}. We caution that while these \textit{Gaia} estimates provide a highly homogeneous baseline across the entire catalog, their absolute reliability for PMS stars is inherently limited. Young stars are often embedded in molecular clouds with patchy dust distributions and anomalous extinction laws. Furthermore, the automated \textit{Gaia} GSP-Phot pipeline suffers from a well-known degeneracy between circumstellar extinction and effective temperature ($A_V$--$T_{\text{eff}}$), particularly for sources with strong infrared excesses. Within our specific sample, the typical formal uncertainties on the derived $A_V$ are on the order of $\sim 0.1 - 0.5$\,mag,  though the true physical uncertainties for the most heavily obscured objects could be systematically larger.

By integrating the dereddened SED over the widest possible wavelength range, VOSA accounts for the significant infrared excess arising from circumstellar dust, which is a key feature of young stellar objects. This approach minimizes the systematic biases that typically affect parametric bolometric corrections. The resulting $L_{\rm bol}$ values are highly reliable, with the dominant source of uncertainty being tied to the distance estimates from \textit{Gaia} and, to a lesser extent, the photometric variability of the sources.

\begin{figure}[t]
    \centering
    \includegraphics[width=\columnwidth]{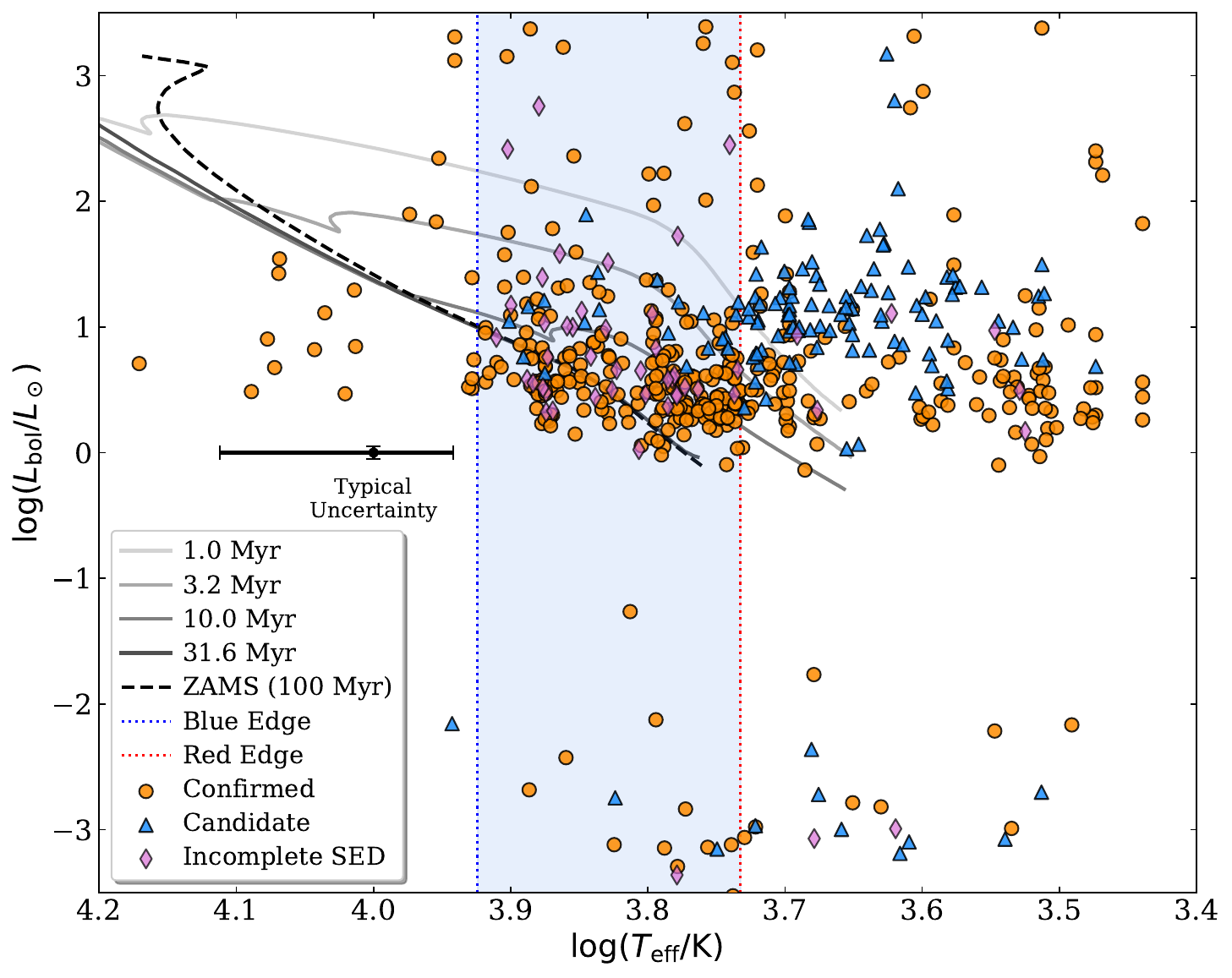}
    \caption{Hertzsprung-Russell diagram of our PMS sample. 
The orange circles, blue triangles, and orchid diamonds represent confirmed disk-bearing stars, 
diskless candidates, and sources with incomplete SEDs, respectively. The shaded blue region 
marks the instability strip ($5400$--$8400$\,K). PARSEC PMS isochrones and the ZAMS ($100$\,Myr) 
are shown as gray-to-black curves. The cross in the lower-left area illustrates the typical 
(mean) uncertainty of the sample; its highly asymmetric horizontal error bar 
($<\Delta T_{\rm eff}> \approx -750$\,K / $+1760$\,K) highlights the degeneracy between effective 
temperature and circumstellar extinction ($T_{\rm eff}$--$A_V$).}
    \label{fig:hr_diagram}
\end{figure}

Using the effective temperatures ($T_{\rm eff}$) retrieved from \textit{Gaia} CU8 (as described in Sect.~\ref{sec:pipeline}) and the bolometric luminosities computed by VOSA, we constructed the Hertzsprung--Russell (HR) diagram for 562 out of the 563 sources in our final sample (excluding a single target that lacks infrared photometry). The resulting plot is presented in Fig.~\ref{fig:hr_diagram}, where we have superimposed the modern PARSEC PMS evolutionary isochrones \citep{Bressan2012,  Nguyen2025} for ages of $1.0$, $3.2$, $10.0$, and $31.6$~Myr, alongside the ZAMS ($100$~Myr). We explicitly note that these standard PARSEC models are computed using the classical constant-mass prescription, starting from a fully convective large-radius configuration and evolving along standard Hayashi and Henyey tracks, rather than modeling early stellar formation from an accreting protostellar seed \citep[see e.g.,][]{2009ApJ...702L..27B, 2011ApJ...738..140H}. As demonstrated by recent theoretical works \citep[e.g.,][]{2022A&A...664A..32S}, early accretion histories leave a significant imprint on the interior structure and asteroseismic properties of PMS stars. However, since the isochrones in this study are utilized strictly as a macroscopic visual reference to confirm the bulk evolutionary status of the sample (verifying their position above the ZAMS) rather than to extract precise asteroseismic parameters, these standard models are sufficient for our current classification purposes.

To visualize the parameter space of our sample, we also marked our operational target selection window in the diagram. We clarify that this shaded area does not represent a formal, luminosity-dependent theoretical instability strip, but rather the fixed empirical temperature boundaries ($5400$--$8400$\,K; $\log(T_{\rm eff}/{\rm K}) \approx 3.73$--$3.92$) adopted by our pipeline. This broad rectangular selection was designed to inclusively encompass the typical effective temperature domains of both $\delta$ Sct and $\gamma$ Dor pulsators \citep[see, e.g.,][for the empirical limits of these classes]{2011A&A...534A.125U, 2018MNRAS.476.3169B}.

The distribution of our targets in Fig.~\ref{fig:hr_diagram} confirms their PMS evolutionary status. 
The vast majority of the \textit{Confirmed} PMS stars (orange circles, predominantly disk-bearing YSOs) are located well above the ZAMS, clustering between the $1.0$ and $10.0$~Myr isochrones. This is fully consistent with the typical lifetime of circumstellar protoplanetary disks, which are expected to dissipate on timescales of $\lesssim 10$~Myr \citep{Haisch2001, Williams2011, Ribas2014}. However, a small subset of targets lies on or slightly below the ZAMS (as detailed later in this section).

Conversely, the \textit{Candidate} PMS sources (blue triangles, interpreted here as predominantly disk-depleted or diskless stars) tend to populate the lower-luminosity regions of the diagram, systematically closer to the ZAMS. Physically, this indicates a more advanced evolutionary stage where the circumstellar dust has already been largely accreted or dispersed. Having exited the main accretion phase, these intermediate-mass stars are likely in the final stages of their gravitational contraction, evolving leftwards along their radiative Henyey tracks to eventually settle onto the hydrogen-burning main sequence.

Furthermore, we note a distinct subset of sources populating the hotter region of the diagram, to the left of the instability strip's blue edge ($\log(T_{\rm eff}) \gtrsim 3.92$). Physically, these objects correspond to more massive, early-type PMS stars, entering the regime of Herbig Ae/Be stars. Their observed variability could be driven by mechanisms typical of hotter pulsators (such as Slowly Pulsating B or $\beta$ Cephei-like instabilities) or by environment-driven photometric variations, such as unsteady accretion and disk obscuration. However, their position in this blue region must be interpreted with caution. As highlighted by the highly asymmetric typical uncertainty bar in the diagram, these embedded young stars suffer from a severe degeneracy between effective temperature and circumstellar extinction ($T_{\rm eff}$--$A_V$). Overestimated reddening corrections can artificially inflate the derived temperatures, potentially scattering genuine instability strip pulsators blueward of their true theoretical positions.

Finally, a small subset of nominally PMS sources lies visibly below the ZAMS (specifically, those scattering at lower luminosities, e.g., $\log(L_{\mathrm{bol}}/L_{\odot}) \lesssim 0$). While post-MS or background contaminants can generally be ruled out based on their robust H$_\alpha$ emission profiles and \textit{Gaia} geometric distances, their apparent underluminous position is likely the result of observational or environmental artifacts. The discrepancy between these specific sources and the majority of the sample may arise from particular viewing geometries or localized conditions. For instance, some of these targets could be systems viewed at high inclinations (e.g., edge-on disks). In such geometric configurations, the bulk of the circumstellar dust directly obscures the stellar photosphere, suppressing the observed optical and near-infrared fluxes and potentially leading to an underestimation of the integrated bolometric luminosity ($L_{\mathrm{bol}}$) by VOSA. Additionally, if these stars are located in or projected against patchy star-forming regions, they might be embedded in denser molecular clumps, suffering from higher local extinction than the rest of the sample. Such localized reddening would exacerbate the degeneracy between stellar effective temperature and circumstellar extinction ($T_{\mathrm{eff}}$--$A_V$), potentially causing highly obscured warm stars to be misclassified as colder objects and artificially shifting them toward the right of the diagram.

When accounting for the asymmetric experimental uncertainties (where the $+1\sigma$ upper bound of the temperature error, often on the order of $\gtrsim 1000$~K for heavily obscured stars, is considered), these displaced sources are fully compatible with positions inside the instability strip and above the ZAMS.

\subsubsection{SED Modeling}
\label{sec:sed_modeling}

To determine the evolutionary stage and physical properties of our candidate PMS oscillators, we analyzed their SEDs by combining photometry from the optical to the MIR regime. The baseline photometry includes data from \textit{Gaia} DR4 ($G$, $G_{BP}$, $G_{RP}$), 2MASS ($J$, $H$, $K_s$), and AllWISE ($W1$, $W2$, $W3$, $W4$) for the entire sample of 563 sources. 

Since the detection of cold protostellar envelopes (e.g., Class I sources; \citealt{Lada1987}) critically depends on data at wavelengths longward of $10\,\mu$m, we divided our dataset into two distinct subsamples. We performed a spatial cross-match (using a 2\arcsec\ search radius) with the Spitzer Enhanced Imaging Products (SEIP) catalog \citep{SEIP2014}, retrieving fluxes in the IRAC (3.6, 4.5, 5.8, and 8.0 $\mu$m) and MIPS (24 $\mu$m) bands for a subsample of 138 sources. For the remaining 425 sources, the lack of robust far-infrared (FIR) photometry prevents reliably constraining the geometry of a possible envelope; therefore, these sources were evaluated solely for the presence of a circumstellar disk.
This specific combination of catalogs provides an optimal and continuous sampling of the stellar energetics, anchoring the unreddened stellar photosphere in the optical/near-infrared (NIR) and comprehensively tracing the onset of any circumstellar disk excess in the MIR up to $\sim 22\,\mu\text{m}$.

\subsubsection{Empirical Classification: The Infrared Spectral Index $\alpha$}
\label{subsec:spectral_index}
Prior to physical modeling, we performed an empirical classification based on the infrared spectral index, $\alpha$, defined as:
\begin{equation}
    \alpha = \frac{d \log(\lambda F_\lambda)}{d \log(\lambda)}
\end{equation}
Following the classification scheme of \citet{Lada1987}, the index was computed via a linear regression on the available mid-infrared (MIR) photometric points for each star, specifically utilizing the \textit{WISE} and \textit{Spitzer} passbands spanning from $\sim 3$ to $\sim 24~\mu$m. Although this empirical classification was originally developed to categorize low-mass T~Tauri stars, the MIR spectral slope remains a robust and valid phenomenological proxy for tracing the evolutionary stage of circumstellar dust even around intermediate-mass pre-main sequence objects (such as Herbig Ae/Be stars). We classified the sources into Class I ($\alpha \ge 0.3$), Flat-spectrum sources ($-0.3 \le \alpha < 0.3$), Class II ($-1.6 \le \alpha < -0.3$), and Class III ($\alpha < -1.6$).

\subsubsection{Multi-grid Fitting Methodology}
\label{subsec:sed_fitting}
The physical SED fitting was performed using the Python package \texttt{sedfitter} \citep{Robitaille2017}. To model the circumstellar environment, we adopted the state-of-the-art grid of synthetic YSO models published by \citet{Richardson2024}, which represents a significant update to the modular radiative transfer models of \citet{Robitaille2017}. To handle systematic uncertainties in cross-calibration among different photometric surveys, we imposed a conservative minimum error of 10\% on all fluxes. 
The free parameters of the models were constrained based on the known physical properties of the observed region, with the visual extinction restricted to $A_V \in [0, 5]$\,mag, adopting the interstellar dust extinction law of \citet{Kim1994}. 

Conversely, although precise \textit{Gaia} parallaxes are available, we opted to leave the distance as a free parameter during the \texttt{sedfitter} runs. This methodological choice was driven by the discrete nature of the pre-computed radiative transfer grids. Imposing a strict astrometric prior on the distance often prevents the fitting algorithm from converging on a valid geometric model, as the rigid flux scaling clashes with the finite sampling of circumstellar parameters (e.g., discrete disk masses and inclinations). Since our primary goal for this step was to reliably identify the radiative topology (i.e., distinguishing between Class~I, II, and III geometries) rather than deriving absolute luminosities---which were already robustly computed via VOSA using exact \textit{Gaia} distances---relaxing the distance parameter significantly improved the convergence rate of the fits. Remarkably, despite the lack of strict astrometric priors in the \texttt{sedfitter} runs, the derived physical classifications exhibit excellent agreement with the independent analysis performed via VOSA. Specifically, we found a ${\sim}95\%$ agreement in the identification of disk-bearing sources (Class I/II) between the two independent methods. This robust cross-validation confirms the physical consistency of our SED modeling, ensuring that the unconstrained distance parameter did not compromise the accurate detection of circumstellar excesses.

We adopted a multi-grid approach for the model topologies. For the non-Spitzer sample, we restricted the parameter space to two geometries: a central star with a passive disk (\texttt{sp--s-i}, Class II) and a naked stellar photosphere (\texttt{s---s-i}, Class III). For the subsample covered by Spitzer (138 sources),the extended spectral coverage up to 24\,$\mu$m allowed us to robustly test a third geometry: a central star embedded in an infalling envelope without bipolar cavities (\texttt{s-p-smi}, Class I).

To resolve the well-known degeneracies inherent in SED modeling, we implemented a custom selection algorithm based on Occam's Razor. Rather than adopting the standard $\chi^2 - \chi_{\mathrm{best}}^2 < 3N$ threshold often used in the literature (where $N$ is the number of data points; e.g., \citealt{Robitaille2017}), we considered as "valid" all models within a stricter, fixed empirical threshold of $\chi^2 - \chi_{\mathrm{best}}^2 < 15.0$. Given that our photometric coverage is highly homogeneous across the sample (typically $N \approx 10$ bands spanning from the optical to the MIR), this fixed value corresponds to a more conservative cut than the canonical $3N \approx 30$, ensuring that only statistically excellent fits are retained before applying our complexity penalty. Among these highly competitive solutions, the algorithm systematically favors the least complex geometry (Naked Star $>$ Disk $>$ Envelope). The most complex geometry (Envelope) was assigned only if the observational \textit{prior} ($\alpha \ge -0.3$) empirically supported its presence and the \texttt{s-p-smi} model provided a statistically valid fit.

\subsubsection{Results and Spitzer Color-Color Diagram}
\label{subsec:sed_results}
The fitting procedure reveals a sample largely dominated by YSOs in the later stages of their pre-main sequence evolution (i.e., Class II and Class III sources).
For the non-Spitzer sample, we identified 359 Class II sources and 45 Class III sources.
Strikingly, within the Spitzer subsample, the fit returned 121 Class II sources and 18 Class III sources, with no objects requiring a protostellar envelope geometry (Class I).

\begin{figure}
    \centering
     \includegraphics[width=\columnwidth]{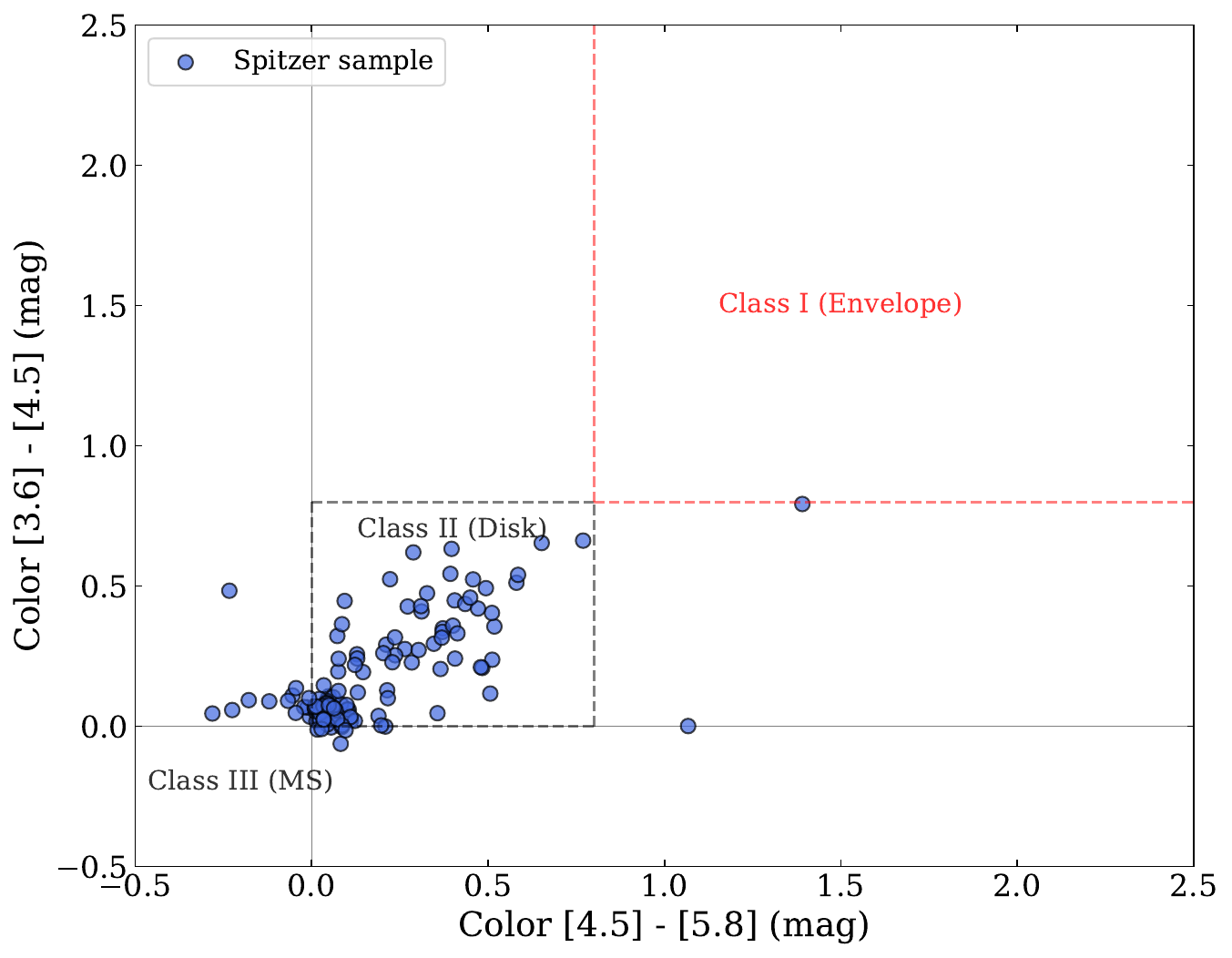}
    \caption{Spitzer (IRAC) color-color diagram for the 138 sources in the subsample. The dashed regions indicate the empirical loci for Class II (black) and Class I (red) sources, defined according to \citet{Allen2004}.}
    \label{fig:spitzer_ccd}
\end{figure}

To independently validate the absence of deeply embedded protostars, we constructed a Spitzer Color-Color Diagram (CCD) ($[4.5]-[5.8]$ vs. $[3.6]-[4.5]$) following the prescription of \citet{Allen2004} and \citet{Gutermuth2009}. Since placing the remaining 425 stars on this specific diagram is impossible due to the lack of IRAC photometry, this plot is not intended as a global census. Instead, it serves as a dedicated, independent empirical validation for the SED modeling of the Spitzer subsample. As illustrated in Figure~\ref{fig:spitzer_ccd}, our Spitzer sources fall entirely outside the theoretical locus expected for Class I objects ($[4.5]-[5.8] > 0.7$ and $[3.6]-[4.5] > 0.7$), clustering instead within the Class II box or near the origin (Class III). This purely empirical diagnostic perfectly corroborates the results obtained from the physical modeling with the \citet{Richardson2024} grid.

The detailed physical parameters derived from the SED modeling and the final evolutionary classification assigned to each individual star are explicitly reported in the Appendix (Tables~\ref{tab:sed_results} and \ref{tab:source_ranking}, respectively).

\subsection{A Multi-Indicator PMS Oscillator Confidence Score}
\label{subsec:pms_score}
The ultimate goal of this multifaceted analysis is to provide a unified scale of reliability for the candidate PMS stars investigated in this work. To synthesize the heterogeneous clues gathered so far into a single metric, we defined a \textit{PMS Oscillator Confidence Score} ranging from 0 to 10. The final score is computed as the sum of three independent categories of criteria:

\begin{enumerate}
    \item \textbf{Empirical Classification (Max 6 points):} Based on the cross-match with Gaia CU7/CU8 properties, $K_s-W2$ colors, and visual H$\alpha$ inspection (see Sect.~\ref{sec:empirical grading}). Points are assigned to encapsulate these diverse confidence levels: Gold (+6), Silver A (+5), Silver B (+4), Silver C and Bronze A (+3), Bronze B (+2), and Bronze C/Others (+1).
    \item \textbf{Radiative Topology (Max 2 points):} +2 points for SEDs successfully fitted by a Class~I/II circumstellar disk or envelope model via \texttt{sedfitter}; +0 points for Class~III (naked stellar photosphere) or unfitted sources.
    \item \textbf{Photometric Excess (Max 2 points):} This criterion is split into two independent diagnostics to solidly confirm the presence of circumstellar dust. We assign +1 point if the \texttt{VOSA} routine detects a statistically significant integrated infrared excess diverging from the underlying stellar atmospheric model. An additional +1 point is assigned if the empirical infrared spectral index is $\alpha \ge -1.6$, indicative of substantial thermal emission from a dusty disk.
\end{enumerate}

Based on the total score, the final target pool is classified into three confidence tiers: \textbf{Robust} ($\ge 8$ pts), \textbf{Strong} ($5-7$ pts), and \textbf{Plausible} ($\le 4$ pts). The breakdown of the criteria and the final assignment for a representative subset of the catalog are provided in Table~\ref{tab:source_ranking} in Appendix.
\begin{table}[!htbp]
    \caption{Summary of the final validation results based on the Multi-Indicator PMS Confidence Score.}
    \label{tab:pms_score_summary}
    \centering
    \begin{tabular}{lccc}
        \hline\hline
        Classification Tier & Score Range & N. Sources & Fraction \\
        \hline
        Robust Candidate & $\ge 8$ & 163 & 29\% \\
        Strong Candidate & $5 - 7$  & 338 & 60\% \\
        Plausible Candidate & $\le 4$ & 62 & 11\% \\
        \hline
        \textbf{Total} & & \textbf{563}  & \textbf{100.0\%} \\
        \hline
    \end{tabular}
\end{table}

\subsubsection{Results of the Scoring Procedure}
\label{subsec:scoring_results}

The application of the PMS Oscillator Confidence Score to our sample of 563 targets yielded excellent results, confirming the purity of the spectroscopic and photometric selection criteria adopted for the preliminary catalog. As summarized in Table~\ref{tab:pms_score_summary}, the sample is distributed across the three confidence tiers, each reflecting a specific evolutionary stage and a varying degree of observational ambiguity.

We identified 163 sources (29\% of the sample) achieving a score between 8 and 10, earning the \textbf{Robust} status. These objects represent the core population of PMS oscillators retaining an optically thick circumstellar disk (analogous to the classical T Tauri or Herbig Ae/Be phase), exhibiting simultaneous spectroscopic accretion signatures, robust radiative disk topologies, and broad-band infrared excesses.

The majority of the sample, comprising 338 sources (60\%), obtained a score between 5 and 7, being classified as \textbf{Strong} candidates. A detailed inspection reveals that these targets are predominantly disk-depleted or weak-line PMS pulsators: while they often lack a massive dusty envelope (scoring lower on the \texttt{sedfitter}, \texttt{VOSA}, and $\alpha$ metrics), their PMS nature is consistently validated by their empirical classes and the presence of filled-in or emitting H$\alpha$ lines from Gaia CU8.

Finally, 62 sources (11\%) fell into the \textbf{Plausible} category (Score $\le 4$). Rather than being outright contaminants, these targets typically represent older sources approaching the ZAMS, or cases where the youth indicators are marginal and degenerate with interstellar reddening. While they remain valid targets for investigation, they strictly require high-resolution spectroscopic follow-ups to definitively confirm their PMS nature.

\subsection*{Treatment of Sources Lacking a Valid SED Fit}

We note that for 45 targets out of the total sample of 563 sources ($\sim 8\%$), the \texttt{sedfitter} algorithm could not converge on a statistically acceptable geometrical model ($\chi^2 - \chi^2_{\text{best}} > 15.0$). This typically occurs due to highly incomplete MIR photometric coverage, severely blended fluxes, or extreme contamination from background molecular cloud emission, which the pre-computed grid models struggle to reproduce accurately.

Unlike rigid filtering criteria, our multi-indicator scoring metric seamlessly integrates these sources. While they are necessarily assigned 0 points for the Radiative Topology criterion due to the lack of a converged model, their infrared properties are still evaluated through the direct calculation of the empirical $\alpha$ index using their available retrieved photometry. Along with their Custom Empirical Class (e.g., Gaia H$\alpha$ flags) and integrated \texttt{VOSA} excesses, this ensures that potentially active PMS oscillators are appropriately ranked within the \textit{Strong} or \textit{Plausible} tiers, rather than being unfairly dismissed solely due to environmental photometric blending in the geometric models.

\section{Independent frequency verification with TESS}
\label{sec:tess_comparison}

To independently validate the frequencies extracted from our catalog and test their robustness, we performed a positional cross-match of our sample with the archival data of the TESS space mission \citep{Ricker2015}. Photometric light curves were queried within a search radius of 21 arcsec, utilizing both the official mission pipeline (SPOC) and community-contributed products (QLP, TASOC, CDIPS, and GSFC-ELEANOR-LITE) to maximize the sample coverage. To prevent spurious effects related to the blending of TESS's large pixels, we applied a strict photometric filter: all sources whose TESS magnitude differed by more than 2.5 magnitudes from the Gaia $G$ magnitude were classified as contaminated and subsequently rejected. 

Out of the initial 563 sources in our catalog, 107 fell outside the TESS observational sectors, 34 were excluded due to corrupted archival files, and 32 were rejected by our photometric blending filter. The remaining 390 valid light curves were automatically cleaned by clipping outliers beyond a 5-sigma threshold relative to the median flux, and then normalized. We emphasize that we did not perform any custom detrending, product-specific optimization, or manual quality control to account for the irregular photometric variability typically induced by thick circumstellar disks in PMS stars. Because the primary scope of this accompaniment paper is to present and validate the \textit{Gaia} DR4 dataset rather than to conduct an in-depth asteroseismic study, this TESS analysis was intentionally designed as a fast, fully automated blind test to independently verify the dominant \textit{Gaia} frequencies using standard archival products. A detailed scientific analysis of these TESS light curves is deferred to future dedicated works. Following this, we applied an iterative pre-whitening algorithm based on the Lomb-Scargle periodogram to extract the top 10 dominant frequencies in amplitude. The choice to extract a fixed pool of 10 frequencies, rather than applying a dynamic signal-to-noise stopping criterion, was made to optimize the cross-match probability. Given the vastly different temporal baselines, passbands, and noise structures between the two missions, a genuine pulsational mode might not rank identically in amplitude in both datasets. Extracting 10 TESS peaks provides a sufficiently deep list to find physical matches, while keeping the automated procedure robust against the high red-noise floors typical of these active stars. These frequencies were compared with the 3 main frequencies extracted from our Gaia data. Two frequencies were considered "consistent" if their relative difference was $\leq$ 1\%.

Out of the 390 successfully processed stars, 64 sources (16.4\%) exhibit at least one fully compatible frequency between TESS and \textit{Gaia}. 

\begin{figure*}    
\centering
\includegraphics[width=\hsize]{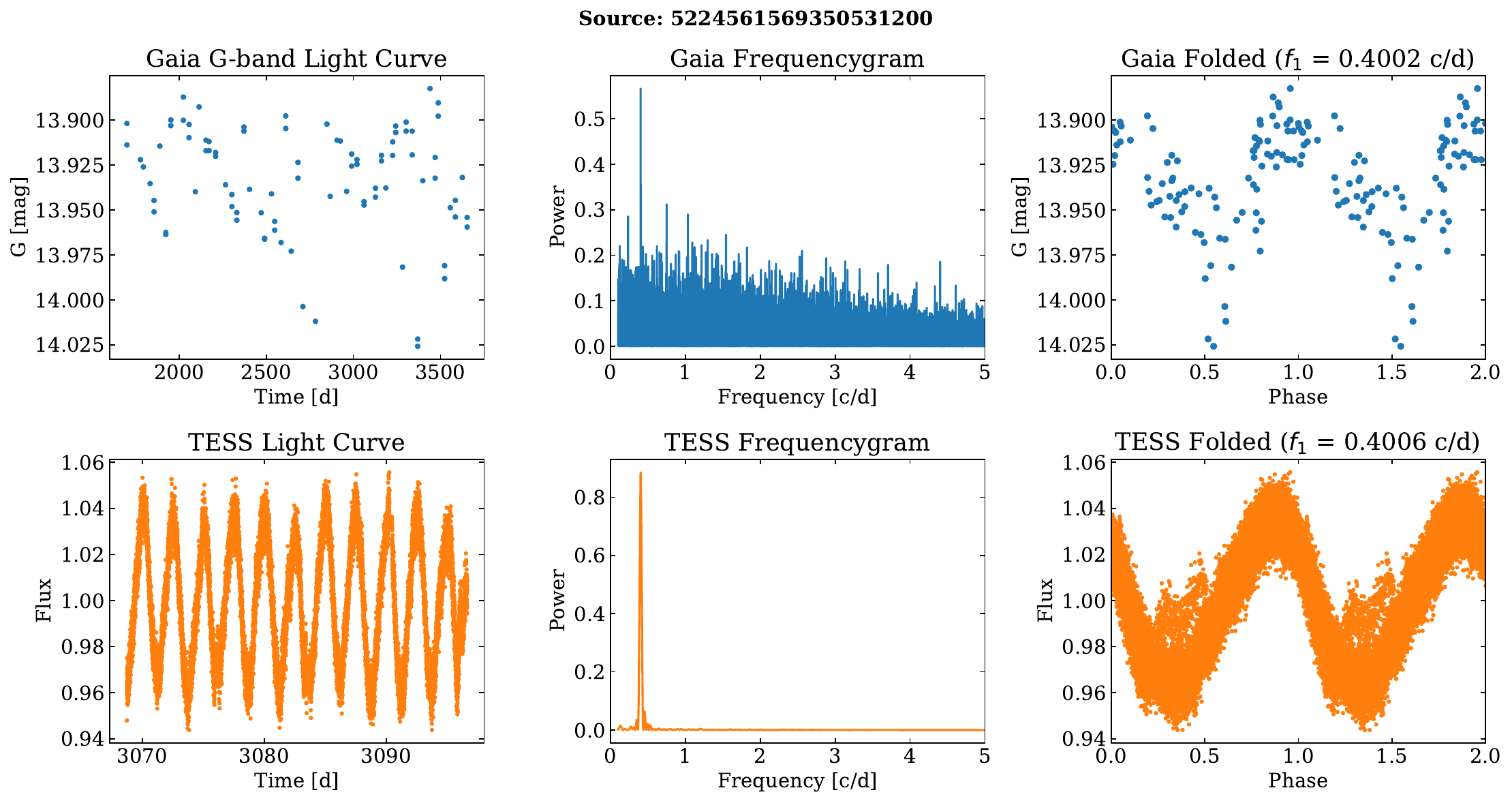}
\caption{Exemplary variability analysis for the candidate PMS oscillator \textit{Gaia} DR4 5224561569350531200. The top row presents the \textit{Gaia} DR4 $G$-band data, while the bottom row displays the high-cadence TESS observations. \textbf{Left panels:} The original time-series light curves. \textbf{Middle panels:} The corresponding amplitude spectra (periodograms), with the primary extracted frequencies highlighted. \textbf{Right panels:} The light curves phase-folded on the dominant frequency ($f_1$). \textbf{Note:} The \textit{Gaia} periodogram and folded curve shown here are for illustrative purposes. Because the DPAC \textit{PMSOscillator} pipeline operates on millions of sources, it performs on-the-fly outlier rejection and sigma-clipping without storing the intermediate cleaned arrays. Therefore, the \textit{Gaia} plots represent an independent \textit{a posteriori} reconstruction from the raw public data, which may exhibit a slightly different noise floor and outlier distribution compared to the exact data array internally processed by the algorithm.}
\label{fig:lc_gaia_tess}
\end{figure*}

To visually illustrate the data quality and the robustness of the extracted signals, Fig.~\ref{fig:lc_gaia_tess} presents an exemplary case (\textit{Gaia} DR4 ID 5224561569350531200) drawn from the subset of targets with consistent TESS and \textit{Gaia} detections.
The figure compares the original light curves, the amplitude spectra, and the phase-folded data across both missions, demonstrating the excellent physical coherence of the primary pulsation mode despite the vastly different observing strategies.

While a 16\% match rate might initially appear modest, this fraction represents a robust validation of our pipeline when considering the intrinsic nature of pre-main sequence (PMS) pulsators and the fundamentally different observing strategies of the two missions. The lack of a direct match for the remaining $\sim84$\% of the sample can be attributed to a combination of physical and observational factors. First, young PMS stars are highly dynamic environments; phenomena such as amplitude modulation, mode switching \citep[e.g.,][]{2016MNRAS.460.1970B}, and transient accretion-driven variability \citep[e.g.,][]{2014AJ....147...82C, 2014AJ....147...83S} can drastically alter the pulsation spectrum between the non-simultaneous \textit{Gaia} and TESS observational epochs. Second, \textit{Gaia}'s sparse temporal sampling makes the amplitude spectra highly susceptible to severe aliasing (as visually demonstrated by the complex alias structures in the \textit{Gaia} amplitude spectrum shown in the middle panel of Fig.~\ref{fig:lc_gaia_tess}), meaning the true physical frequency might be hidden among high-amplitude alias peaks. Finally, the distinct photometric passbands imply different mode amplitude ratios, and TESS's micro-magnitude precision routinely detects low-amplitude modes that fall entirely below \textit{Gaia}'s detection threshold.

Nevertheless, the analysis of the match distribution 
reveals that the vast majority of matches occur at the primary peak ($f_1$) extracted from the TESS data. This underscores a crucial point: when a pulsational signal is physically stable and robust enough to dominate the flux variation across different epochs and photometric passbands, our \textit{Gaia} pipeline accurately recovers it.

A deeper breakdown of the cross-match yields crucial insights into the data origin. The highest consistency rate (22.2\%) was achieved for targets processed by the official SPOC pipeline, which typically targets pre-selected stars with high-cadence observations. Conversely, community pipelines relying on Full Frame Images (FFIs), such as QLP, exhibited a significantly lower match rate (11.5\%). This discrepancy highlights that, for targets falling outside TESS high-priority lists—where spatial resolution is critical and FFI extraction might suffer from crowding or insufficient temporal cadence—Gaia's specific baseline and spatial resolution prove to be more adequate and highly complementary. 

The individual IDs of the ten exceptional sources exhibiting multiple simultaneous frequency matches between the \textit{Gaia} and TESS datasets are detailed, along with their extracted frequencies, in Table~\ref{tab:multiple_matches} in the Appendix. Specifically, we identified eight sources where two distinct \textit{Gaia} frequencies matched two TESS frequencies (double matches), and two sources where all three extracted frequencies matched (triple matches), with all matches falling within the adopted $\le 1\%$ relative tolerance.  
Interestingly, Table~\ref{tab:multiple_matches} highlights a recurrent phenomenon across several targets where \textit{Gaia} detects two closely spaced frequencies that both match a single primary frequency extracted by TESS ($f_1$). Representative examples of this behavior are targets \textit{Gaia} DR4 5224561569350531200 and \textit{Gaia} DR4 5525362936821047424.

This behavior is a direct consequence of the distinct observing strategies: Gaia's sparse but multi-year temporal baseline allows it to resolve (or alias) closely spaced peaks, whereas the continuous but much shorter temporal baseline of a single TESS sector tends to merge them into a single, unresolved dominant peak. This finding further emphasizes the high degree of complementarity between the two missions.

\section{Cross-match with literature and new PMS candidates}
~\label{sec:literature_crossmatch}
To place our final catalog of 563 pulsating PMS candidates in a broader context, evaluate its novelty (i.e., to systematically investigate whether their pre-main sequence nature or pulsational variability were already known in the literature), and validate our selection criteria, we cross-matched our sample with several comprehensive literature catalogs of young stellar objects, as well as with the upcoming \textit{Gaia} DR4 Specific Object Studies (SOS) YSO catalog (queried from the \texttt{vari\_yso} table; \citep{DR4-DPACP-250}. Specifically, we queried the literature catalogs by \citet{Vioque2020}, the SPICY catalog \citep{Kuhn2021}, \citet{Zari2018}, \citet{Marton2019, Marton2023}, and the recent work by \citet{Delfini2025}, utilizing a matching radius of 5 arcseconds. Additionally, we queried the SIMBAD database to retrieve the general historical classification and any previously reported variability status of our targets. The summary of the matches is presented in Table \ref{tab:literature_summary}.

From the literature cross-match alone, we found that 121 of our candidates were entirely absent from all the aforementioned studies. However, the cross-match with the \textit{Gaia} \texttt{vari\_yso} catalog revealed a remarkable agreement, independently confirming 393 of our 563 sources ($70\%$). Notably, of the 121 previously undocumented candidates, 29 are confirmed by the \textit{Gaia} \texttt{vari\_yso} catalog, providing strong independent validation of their pre-main sequence nature.

Simultaneously, this combined cross-match reveals that 92 of our pulsating PMS candidates (comprising 4 robust, 66 strong, and 22 plausible sources) are absent from both the broader literature census and the \textit{Gaia} \texttt{vari\_yso} catalog. While two of these are already known PMS oscillators, the remaining 90 represent completely novel discoveries successfully identified by our pipeline.

The summary of the matches is presented in Table~\ref{tab:literature_summary}.
\begin{table}[h]
    \caption{Summary of the cross-match with the official \textit{Gaia} DR4 YSO catalog and previous literature.}
    \label{tab:literature_summary}
    \centering
    \resizebox{\columnwidth}{!}{
    \begin{tabular}{lc}
        \hline\hline
        Reference Catalog & Number of Matches \\
        \hline
        \textit{Gaia} DR4 YSO (CU7) & 393 \\
        \citet{Marton2023}  & 137 \\
        \citet{Vioque2020}  & 133 \\
        \citet{Delfini2025} & 76 \\
        \citet{Zari2018}    & 73 \\
        \citet{Kuhn2021}    & 47 \\
        \citet{Marton2019}  & 0 \\
        \hline
        \textbf{Total unique matched sources} & 471 \\
        \hline
        \multicolumn{2}{c}{\textit{Sources Absent from Above Catalogs}} \\
        \hline
        Known PMS oscillators\tablefootmark{a} & 2 \\
        Present in SIMBAD (misclassified) & 26 \\
        Completely unknown (absent from SIMBAD) & 64 \\
        \hline
        \textbf{Total Absent Sources} & 92 \\
        \textbf{Total Novel Candidates} & 90 \\
        \hline
    \end{tabular}
    }
    
\end{table}

Our analysis reveals that 471 sources (about 83\% of our sample) are successfully recovered by at least one of the queried YSO catalogs. The highest overlap is naturally found with the official \textit{Gaia} DR4 YSO catalog, which independently confirms 393 of our targets. The successful recovery of such a large fraction of our sample by both literature studies and the CU7 pipeline strongly and independently validates our preliminary selection criteria and the effectiveness of the \textit{PMSoscillator} algorithm.

Most remarkably, however, 92 sources (about 17\% of the sample) are entirely absent from all the investigated PMS/YSO catalogs, including the current \textit{Gaia} DR4 YSO release, thus representing newly proposed PMS candidates. A closer inspection of these unique identifications reveals two distinct sub-populations:
\begin{itemize}
    \item {Known PMS oscillators missing from census catalogs (2 sources):} Despite being confirmed PMS pulsators in dedicated variability studies (namely, \textit{Gaia} DR4 3326895273940119680 and \textit{Gaia} DR4 3131327069149922944; see Table~\ref{tab:manual_targets} for their discovery references), these two sources are notably absent from all the broad YSO literature catalogs investigated in our cross-match.
    \item \textbf{Previously misclassified sources:} 26 of these candidates are present in the SIMBAD database but lack any designation related to young stellar phases. They are mostly classified as generic catalog stars (e.g., HD, TYC) or generic infrared sources (e.g., 2MASS, WISE). Our robust photometric extraction allows us to propose, for the first time, their classification as genuine PMS variables.
    \item \textbf{Completely unknown sources:} The remaining 64 candidates are completely absent even from the SIMBAD database, marking them as entirely unclassified objects prior to this study. 
\end{itemize}

In total, this yields 90 genuinely novel pulsating PMS candidates (the misclassified and unknown subpopulations).
The fact that these 90 previously uncatalogued sources not only satisfy our strictest astrometric and photometric selection criteria, but also exhibit dominant pulsational signatures, strongly supports their genuine nature as young pulsators. This highlights a crucial strength of our methodology: the \textit{PMSOscillator} pipeline is highly complementary to standard searches, efficiently uncovering hidden or previously overlooked young stellar populations that might lack the extreme emission features or infrared excesses typically required by traditional YSO classification schemes.

A sample excerpt of the catalog is provided in Table~\ref{tab:validation_summary} to illustrate its format and columns. The complete, machine-readable catalog containing all 563 targets and their associated parameters is available electronically at the CDS.


\section{Conclusions and future developments}
\label{sec:conclusions}

In this paper, we presented the results of the first official run of the \textit{PMSoscillator} working package within the CU7  --\textit{Gaia} DR4 framework. Our automated pipeline successfully identified and parameterized intermediate-mass PMS pulsating stars, demonstrating the immense potential of \textit{Gaia} time-series photometry when combined with astrometric and multi-wavelength indicators. 

To facilitate future follow-up observations and community use, we release the complete, unified catalog of our analyzed PMS oscillators electronically at the CDS. A sample excerpt illustrating its format and columns is provided in Table~\ref{tab:official_extended} in the Appendix A.

This master table synthesizes the pulsational properties, the final evolutionary ranking derived from our multi-wavelength SED modeling, and the specific sample membership for all the investigated sources.

To optimize the data processing volume while targeting the regions with the highest density of young stellar populations, our selection strategy was deliberately focused on the Galactic plane ($|b| < 15^\circ$). Constrained by the strict validation deadline mandated for the official catalog release, our initial identification process yielded a primary dataset of 323 PMS candidates. Subsequently, an extended re-evaluation of the preliminary candidate pool allowed us to recover 240 additional genuine targets. Unifying these subsets resulted in a final, robust catalog of 563 pulsating PMS candidates.

To properly assess the reliability of our sample, we introduced a multi-parametric ranking system based on astrometric, photometric, and variability indicators. Out of the total sample, we classified 163 sources as \textit{robust} candidates (highest confidence), 338 as \textit{strong}, and 62 as \textit{plausible} PMS stars. A thorough cross-match with recent YSO catalogs revealed that 90 of our targets are newly proposed pulsating PMS candidates. Remarkably, the vast majority of these new identifications fall into our high-confidence ranking tiers, proving the efficiency and purity of our selection criteria in uncovering previously overlooked young stellar populations.

Furthermore, we quantitatively tested the reliability of our frequency extraction module by performing an independent analysis using high-cadence TESS archival data. Despite intrinsic instrumental differences, up to 22.2\% of the high-cadence targets showed at least one matching frequency (mostly the dominant peak, $f_1$). This comparison highlighted a key physical advantage of \textit{Gaia}'s observational strategy: its multi-year baseline allows us to accurately resolve closely spaced pulsation frequencies (e.g., due to rotational splitting) that TESS intrinsically blends into a single unresolved peak during a short 27-day sector. 
As detailed in Table~\ref{tab:multiple_matches}, clear examples of this capability are sources \textit{Gaia} DR4 5224561569350531200 and \textit{Gaia} DR4 5525362936821047424, among several others, where \textit{Gaia} successfully extracted two distinct, closely spaced frequencies matching a single blended TESS primary peak.

Ultimately, the publication of this comprehensively validated catalog provides the asteroseismic community with a high-quality, homogeneous sample of intermediate-mass pulsaating young stars. The simultaneous availability of robust geometric distances, physical circumstellar properties, and multi-year oscillation frequencies offers unprecedented constraints to test PMS theoretical evolutionary tracks and interior models. Moreover, our newly identified targets -- especially those in the \textit{Robust} and \textit{Strong} tiers -- represent ideal candidates for future ground-based high-resolution spectroscopic follow-ups, which are essential to accurately map their chemical abundances, rotational velocities, and ongoing star-disk accretion dynamics.

Looking ahead to \textit{Gaia} Data Release 5 (DR5), we plan to significantly expand the capabilities and robustness of the \textit{PMSoscillator} pipeline. Our primary upgrades will focus on the following key areas:
\begin{itemize}
    \item \textbf{Full-sky Census:} We will remove the Galactic plane spatial constraint, extending our search to higher latitudes and performing a true full-sky census of pulsating PMS stars. While young stellar populations are predominantly concentrated along the Galactic disk, a strict low-latitude cut (such as $|b| < 15^\circ$) excludes well-known nearby star-forming regions that extend to higher latitudes (most notably prominent parts of the Orion complex, which extend down to $b \approx -20^\circ$) as well as potential runaway young stars. Lifting this constraint will significantly improve our sample completeness for extended nearby complexes.
    \item \textbf{Enhanced Frequency Extraction:} To effectively mitigate the impact of residual instrumental artifacts (such as the $4\,\mathrm{d}^{-1}$ satellite scanning law), we will increase the maximum number of extracted frequencies per source from the \textit{Gaia} light curves beyond the current three-frequency limit. This will provide a crucial algorithmic workaround, allowing the pipeline to bypass strong spurious signals and successfully capture genuine, lower-amplitude astrophysical modes that would otherwise be obscured.
    \item \textbf{Spectroscopic Youth Diagnostics:} A major improvement in our selection logic will be the exploitation of the $r$ versus $r-H_\alpha$ color-magnitude diagram (where $r$ represents the synthesized red photometric magnitude). By synthesizing the respective magnitudes directly from the \textit{Gaia} XP epoch spectra, we will introduce a powerful, self-consistent youth diagnostic. In the DR5 pipeline, this purely spectroscopic plane will serve as a primary indicator of youth, replacing a large portion of the a posteriori selection currently relying on ALLWISE infrared excesses and making the pipeline significantly more autonomous against environmental blending.

\end{itemize}

Given that DR5 will cover a temporal baseline roughly twice as long as DR4, we anticipate an unprecedented frequency resolution for asteroseismic modeling, paving the way for a substantial increase in the volume and quality of the analyzed pulsating young stellar population.
\begin{acknowledgements}
      This work presents results from the European Space Agency (ESA) space mission {\it Gaia}. {\it Gaia} data are being processed by the {\it Gaia} Data Processing and Analysis Consortium (DPAC). Funding for the DPAC is provided by national institutions, in particular the institutions participating in the {\it Gaia} Multilateral Agreement (MLA). The {\it Gaia} mission website is \url{https://www.cosmos.esa.int/gaia}. The {\it Gaia} archive website is \url{https://archives.esac.esa.int/gaia}. The detailed list of acknowledgements for the {\it Gaia} mission and data processing can be found in \citet{DR4-DPACP-297} and at \url{https://gea.esac.esa.int/archive/documentation/GDR4/Miscellaneous/sec_acknowl}. Instructions for how to acknowledge the use of {\it Gaia} data are given at \url{https://www.cosmos.esa.int/web/gaia-users/credits}.\\
      The Italian participation in DPAC has been supported by Istituto Nazionale di
Astrofisica (INAF) and the Agenzia Spaziale Italiana (ASI) through grants 
I/037/08/0,  I/058/10/0,  2014-025-R.0, 2014-025-R.1.2015, 2018-24-HH.0 and 2025-10-HH.0 (PI M.G. Lattanzi), and grant 2025-10-HH.0 (PI M.G. Lattanzi to June 2026; PI R. Drimmel from June 2026 on) to INAF.
\end{acknowledgements}

\bibliographystyle{aa}
\bibliography{references}

\clearpage
\appendix

\section{Supplementary figures and master catalogs}
\label{sec:appendix_A}

This appendix provides supplementary figures and master tables detailing the photometric, spectroscopic, and temporal properties of the analyzed pre-main sequence candidates. The tables provide excerpts of the official \textit{Gaia} DR4 variability parameters, validation summaries from literature and TESS cross-matches, and the comprehensive multi-indicator ranking catalog.

\begin{table*}[!htbp]
\caption{Excerpt of the official \textit{Gaia} DR4 catalog for pre-main sequence oscillators.}
\label{tab:official}
\centering
\resizebox{\textwidth}{!}{
\begin{tabular}{l c c c c c c c c c c}
\hline\hline
\noalign{\smallskip}
Solution ID & Source ID & $N_f$ & $\vec{f}_G$ & $\sigma_{f}$ & $\vec{A}_G$ & $\sigma_{A}$ & $\vec{\phi}_G$ & $\sigma_{\phi}$ & SNR & Class \\
 & & & (d$^{-1}$) & (d$^{-1}$) & (mag) & (mag) & (rad) & (rad) & & \\
\noalign{\smallskip}
\hline
\noalign{\smallskip}
375733909536726933 & 2066283825235194880 & 3 & (1.09, 0.36, 0.48) & (1.4e-5, 2e-6, 4e-6) & (0.014, 0.017, 0.014) & (1.6e-3, 2.1e-3, 1.7e-3) & (1.09, 4.53, 1.33) & (0.09, 0.10, 0.12) & (22.5, 21.3, 21.7) & $\gamma$ Dor \\
375733909536726933 & 2066814820632934528 & 3 & (12.55, 0.98, 11.58) & (3e-6, 2e-7, 3e-6) & (0.0026, 0.0023, 0.0022) & (7e-10, 6e-10, 6e-10) & (3.05, 3.16, 1.90) & (2e-7, 2e-7, 2e-7) & (17.3, 19.4, 16.6) & Hybrid \\
... & ... & ... & ... & ... & ... & ... & ... & ... & ... & ... \\
\noalign{\smallskip}
\hline
\end{tabular}
}
\tablefoot{The table lists the primary variability parameters provided by the \textit{PMSOscillator} module queried from the \texttt{vari\_pms\_oscillator} table. The columns correspond to the database fields: \texttt{num\_frequencies} ($N_f$), \texttt{pms\_frequencies\_g} ($\vec{f}_G$), \texttt{pms\_amplitudes\_g} ($\vec{A}_G$), \texttt{pms\_phases\_g} ($\vec{\phi}_G$), their respective errors ($\sigma$), the SNR (\texttt{sn\_freq\_g}), and the \texttt{membership\_pms\_osc} flag. A full version can be retrieved via the Gaia DR4 database, using for example the SQL command: \texttt{select * from vari\_pms\_oscillator}.}
\end{table*}

\begin{table*}[h]
    \caption{SED fitting results for the different modeled geometries.}
    \label{tab:sed_results}
    \centering
    \begin{tabular}{lccc}
        \hline\hline
        Geometry (Class) & Richardson (2024) Model & N. Sources (Non-Spitzer) & N. Sources (Spitzer) \\
        \hline
        Envelope + Disk (Class I) & \texttt{s-p-smi} & N/A & 0 \\
        Circumstellar Disk (Class II) & \texttt{sp--s-i} & 359 & 121 \\
        Naked Photosphere (Class III) & \texttt{s---s-i} & 45 & 18 \\
        \hline
    \end{tabular}
\end{table*}

\begin{table*}[!htbp]
\centering
\caption{Final selection ranking of the pre-main sequence candidates. The Total Score (Max 10) integrates the empirical classification, radiative transfer geometric modeling, and photometric infrared excess.}
\label{tab:source_ranking}
\centering

\resizebox{\textwidth}{!}{%
\begin{tabular}{lcccccccl}
\hline\hline
Gaia ID & Folded\_LC\_Class &Custom Class & SED Class & VOSA Excess & $\alpha$ & Score & Rank & Sample \\
\hline
475125916697649664 & 2 &Gold & I/II & Yes & 1.02 & 10 & Robust &Primary\_Gaia\_Query\\
3219206154472308480 & 2 &Silver A & I/II & Yes & 1.20 & 9 & Robust & Extended\_Sample\\
...&...&...&...&...&...&...&...&...\\
\hline
\end{tabular}%
} 

\tablefoot{
\textbf{Folded\_LC\_Class}: Class 1 (clean periodicity), Class 2 (noisy but coherent modulation), Class 3 (suspected eclipsing binaries or rotational
modulation), and Class 4 (incoherent/spurious detections) see Fig. \ref{fig:taxonomy_classes}.\newline
\textbf{Custom Class (Max 6 pts):} Gold (+6), Silver A (+5), Silver B (+4), Silver C (+3), Bronze A (+3), Bronze B (+2), Bronze C/Others (+1). \newline
\textbf{SED Class (Max 2 pts):} I/II disk/envelope (+2), III/Unfitted (+0). \newline
\textbf{Photometric Excess (Max 2 pts):} Statistically significant VOSA IR excess (+1); Spectral index $\alpha \ge -1.6$ (+1).
A full version of this catalog is available in electronic form at the CDS.}
\end{table*}

\begin{table*}[!htbp]
\caption{Validation summary of the PMS candidate sample.}
\label{tab:validation_summary}
\centering
\resizebox{\textwidth}{!}{
\begin{tabular}{lccccccl}
\hline\hline
\noalign{\smallskip}
Gaia DR4 ID & Folded\_LC\_Class&Rank & \multicolumn{2}{c}{TESS} & Literature\tablefootmark{a} & SIMBAD &Sample\\
\cline{4-5}
\noalign{\smallskip}
 & & & Valid Data & Freq. Match & & &\\
\noalign{\smallskip}
\hline
\noalign{\smallskip}
3219123038265248128 & 3 &Strong    & Yes & Yes & 5, 7 & 2MASS J05454167-0004024 & Extended\_Sample\\
5533416000505257472 & 1 &Strong    & Yes & Yes &  7 & --- & Primary\_Gaia\_Query\\
...                 & ...       & ... & ... & ... & ...& ...& ...\\
\noalign{\smallskip}
\hline
\end{tabular}
}
\tablefoot{
This is a sample of the full table, which is available at the CDS. \\
The TESS columns indicate the availability of valid high-cadence photometric data ("Valid Data") and whether at least one extracted frequency matches the Gaia data within a 1\% tolerance ("Freq. Match"). \\
\tablefoottext{a}{Literature codes: 
(1) \citet{Vioque2020}; 
(2) \citet{Kuhn2021}; 
(3) \citet{Zari2018}; 
(4) \citet{Marton2019}; 
(5) \citet{Marton2023}; 
(6) \citet{Delfini2025}; 
(7) \textit{Gaia} DR4 YSO (CU7). 
A dash (--) indicates a completely new PMS candidate absent from these catalogs.}
}
\end{table*}

\begin{table*}[!htbp]
\caption{Stars showing multiple robust frequency matches between Gaia and TESS.}
\label{tab:multiple_matches}
\centering
\resizebox{\textwidth}{!}{
\begin{tabular}{ll cc cc cc l}
\hline\hline
\noalign{\smallskip}
Gaia DR4 ID & TESS Pipeline & \multicolumn{2}{c}{Pair 1 (d$^{-1}$)} & \multicolumn{2}{c}{Pair 2 (d$^{-1}$)} & \multicolumn{2}{c}{Pair 3 (d$^{-1}$)} & Sample\\
\cline{3-4} \cline{5-6} \cline{7-8}
\noalign{\smallskip}
 & & Gaia $f_1$ & TESS Match & Gaia $f_2$ & TESS Match & Gaia $f_3$ & TESS Match &\\
\noalign{\smallskip}
\hline
\noalign{\smallskip}
\multicolumn{9}{c}{\textit{Triple Matches}} \\
\noalign{\smallskip}
3219123038265248128 & TASOC             & 1.1006 & 1.0997 ($f_1$) & 3.3017 & 3.3014 ($f_3$) & 2.2012 & 2.1998 ($f_2$) & Extended\_Sample \\
5533416000505257472 & QLP               & 0.3807 & 0.3805 ($f_4$) & 0.3801 & 0.3801 ($f_6$) & 0.7611 & 0.7610 ($f_2$) & Primary\_Gaia\_Query \\
\noalign{\smallskip}
\multicolumn{9}{c}{\textit{Double Matches}} \\
\noalign{\smallskip}
5224561569350531200 & SPOC              & 0.4002 & 0.4006 ($f_1$) & 0.4016 & 0.4006 ($f_1$) & 13.8179 & -- & Extended\_Sample \\
5525362936821047424 & CDIPS             & 0.3702 & 0.3695 ($f_2$) & 0.3695 & 0.3695 ($f_2$) & 15.9612 & -- & Extended\_Sample \\
5617742735561840000 & GSFC-ELEANOR-LITE & 0.3161 & 0.3157 ($f_1$) & 24.0038 & 24.0012 ($f_4$) & 24.3099 & -- & Primary\_Gaia\_Query \\
5524614959673164032 & CDIPS             & 0.6045 & 0.6028 ($f_1$) & 1.1052 & 1.1081 ($f_4$) & 24.2962 & -- & Extended\_Sample \\
2164419155041152000 & CDIPS             & 0.3220 & 0.3209 ($f_1$) & 0.3215 & 0.3209 ($f_1$) & 15.7498 & -- & Extended\_Sample \\
5331621463223485568 & GSFC-ELEANOR-LITE & 0.5362 & 0.5367 ($f_1$) & 0.5369 & 0.5367 ($f_1$) & 11.9320 & -- & Extended\_Sample \\
3327675759693064832 & TASOC             & 0.6163 & 0.6131 ($f_5$) & 13.2983 & -- & 24.1835 & 24.0011 ($f_2$) & Extended\_Sample \\
4272651440503057152 & QLP               & 2.0745 & 2.0725 ($f_1$) & 2.0753 & 2.0725 ($f_1$) & 3.9985 & -- & Primary\_Gaia\_Query \\
\noalign{\smallskip}
\hline
\end{tabular}
}
\tablefoot{The table pairs each dominant Gaia frequency with its corresponding TESS counterpart. The index in parentheses indicates the ranking of the TESS peak (e.g., $f_1$ is the primary peak extracted during the pre-whitening). Missing entries (--) indicate frequencies that did not pass the 1\% matching threshold.}
\end{table*}

\begin{table*}[!htbp]
\caption{Comprehensive master catalog of the analyzed pre-main sequence oscillators, combining \textit{Gaia} DR4 variability parameters,  the visual taxonomy of the phase-folded light curve (Folded\_LC\_Class), the evolutionary robustness rank derived from our SED analysis, and the sample flag.}
\label{tab:official_extended}
\centering
\resizebox{\textwidth}{!}{
\begin{tabular}{l  cc cc cc c c c c c}
\hline\hline
\noalign{\smallskip}
 Source ID  & $\vec{f}_G$ & $\sigma_{f}$ & $\vec{A}_G$ & $\sigma_{A}$ & $\vec{\phi}_G$ & $\sigma_{\phi}$ & SNR & Class & Folded\_LC\_Class& Rank & Sample\\
 & (d$^{-1}$) & (d$^{-1}$) & (mag) & (mag) & (rad) & (rad) & & & & \\
\noalign{\smallskip}
\hline
\noalign{\smallskip}
2066283825235194880 &  (1.09, 0.36, 0.48) & (1.4e-5, 2e-6, 4e-6) & (0.014, 0.017, 0.014) & (1.6e-3, 2.1e-3, 1.7e-3) & (1.09, 4.53, 1.33) & (0.09, 0.10, 0.12) & (22.5, 21.3, 21.7) & $\gamma$ Dor &4 &Strong & Primary\_Gaia\_Query\\
2066814820632934528 &  (12.55, 0.98, 11.58) & (3e-6, 2e-7, 3e-6) & (0.0026, 0.0023, 0.0022) & (7e-10, 6e-10, 6e-10) & (3.05, 3.16, 1.90) & (2e-7, 2e-7, 2e-7) & (17.3, 19.4, 16.6) & Hybrid &4 &Strong & Primary\_Gaia\_Query \\
 ... &  ... & ... & ... & ... & ... & ... & ... & ... & ... & ...& ...\\
\noalign{\smallskip}
\hline
\end{tabular}
}
\tablefoot{A full version of this catalog is available in electronic form at the CDS.}
\end{table*}
\begin{figure*}[!htbp]
    \centering
    \includegraphics[width=1\linewidth]{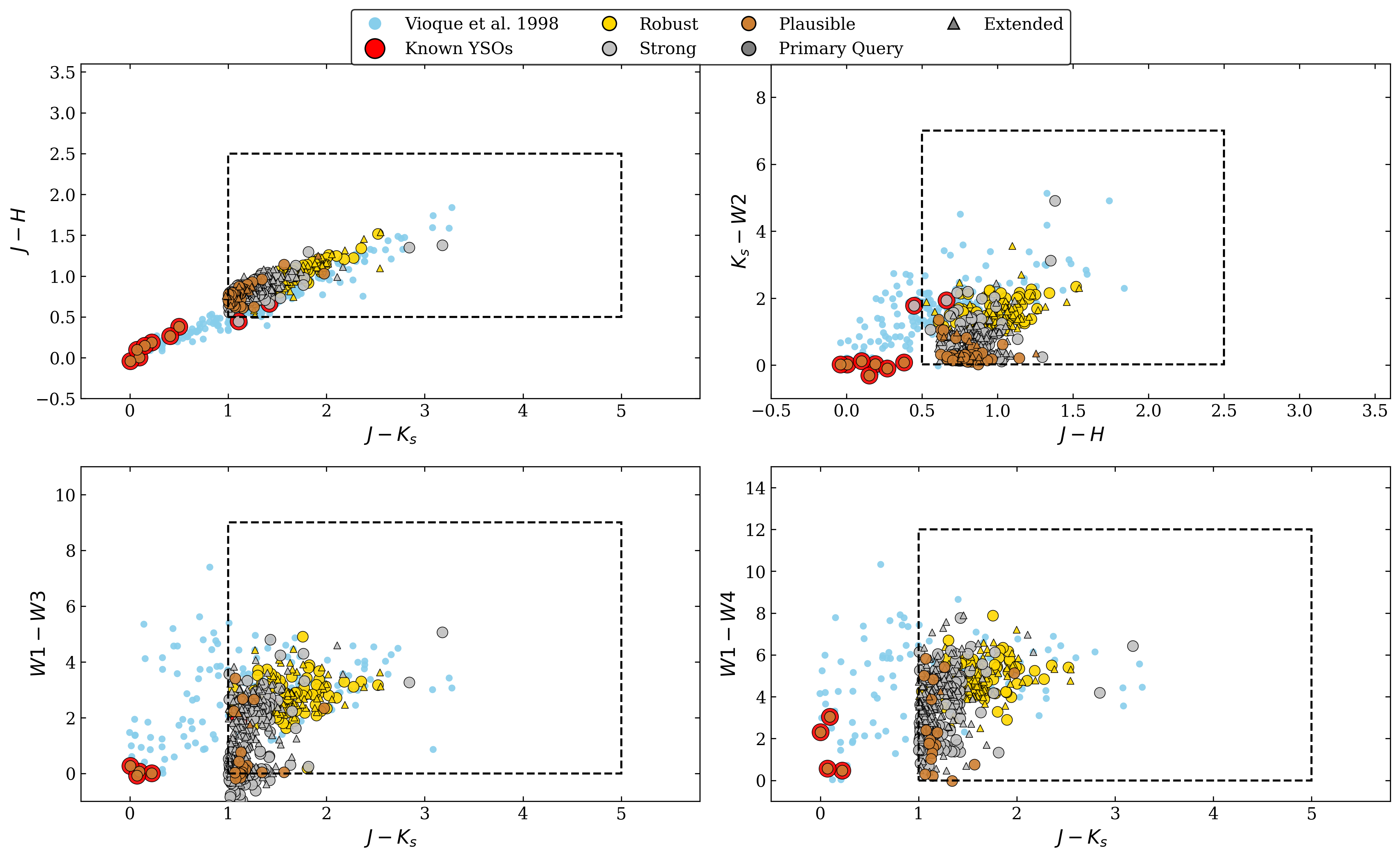}
    \caption{Near- and mid-infrared color-color diagrams highlighting the photometric selection loci for the pre-main sequence (PMS) candidate sample. \textit{Top-left panel:} $(J - H)$ vs. $(J - K_s)$ diagram. \textit{Top-right panel:} $(K_s - W2)$ vs. $(J - H)$ diagram. \textit{Bottom-left panel:} $(W1 - W3)$ vs. $(J - K_s)$ diagram. \textit{Bottom-right panel:} $(W1 - W4)$ vs. $(J - K_s)$ diagram. Light blue symbols represent the reference PMS catalog from \citet{Vioque2018}, while red symbols mark previously known YSO candidates (with larger red outlines highlighting cataloged known sources within our sample). Our candidate stars are color-coded according to their multi-indicator PMS confidence score: \textit{Robust} (gold), \textit{Strong} (silver), and \textit{Plausible} (bronze). Symbol shapes indicate the sample origin, distinguishing between the primary \textit{Gaia} DR4 query (circles) and the extended sample (triangles). Black dashed rectangles outline the conservative photometric boundaries defined to select sources with circumstellar infrared excess (summarized in Table~\ref{table:color}).}
\label{fig:color_color_diagrams}
\end{figure*}

\begin{figure*}[ht]
    \centering
    \begin{subfigure}{0.32\textwidth}
        \includegraphics[width=\linewidth]{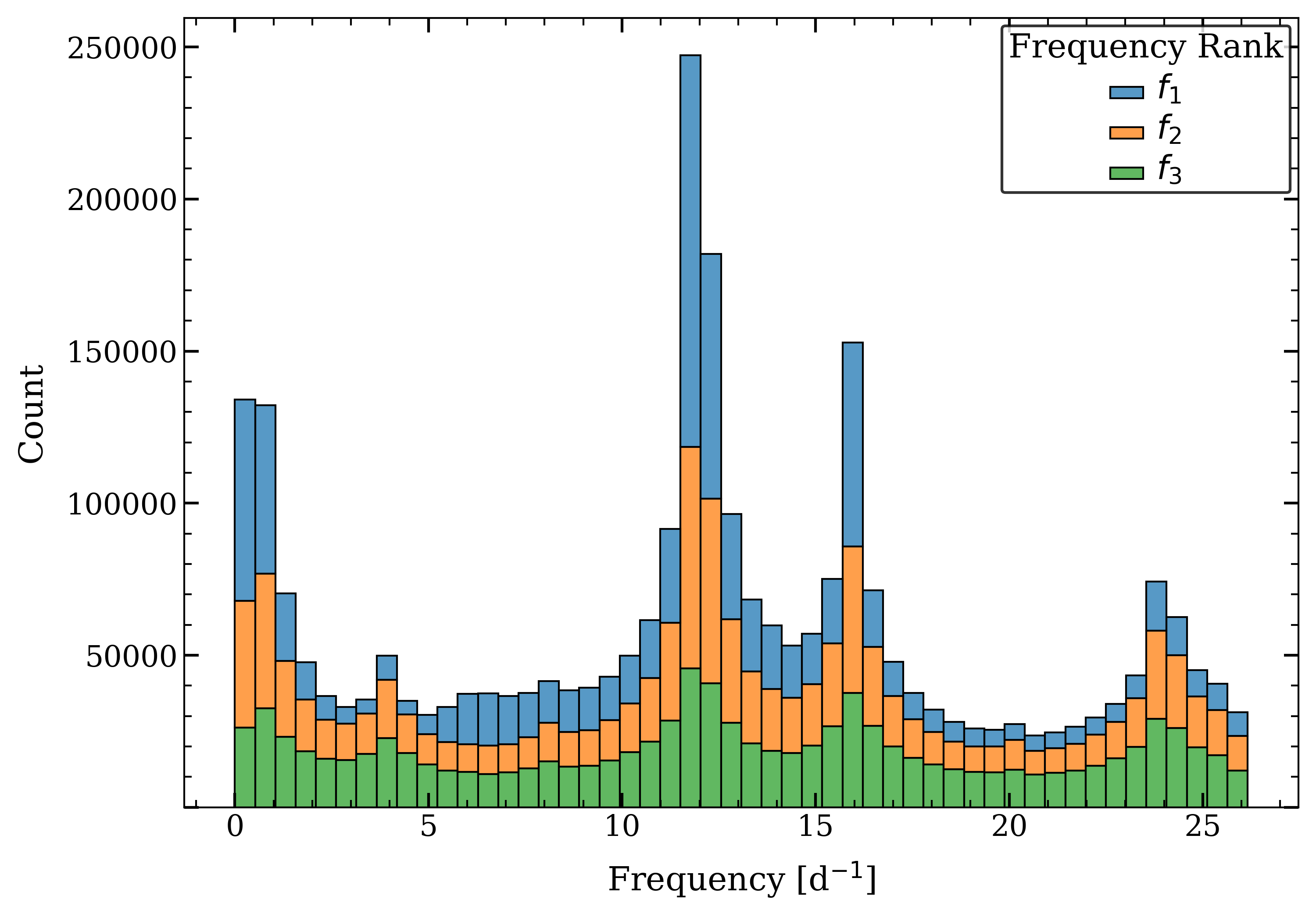}
        \caption{Total Catalog Frequencies}
        \label{fig:Total_Hist_Freq}
    \end{subfigure}\hfill
    \begin{subfigure}{0.32\textwidth}
        \includegraphics[width=\linewidth]{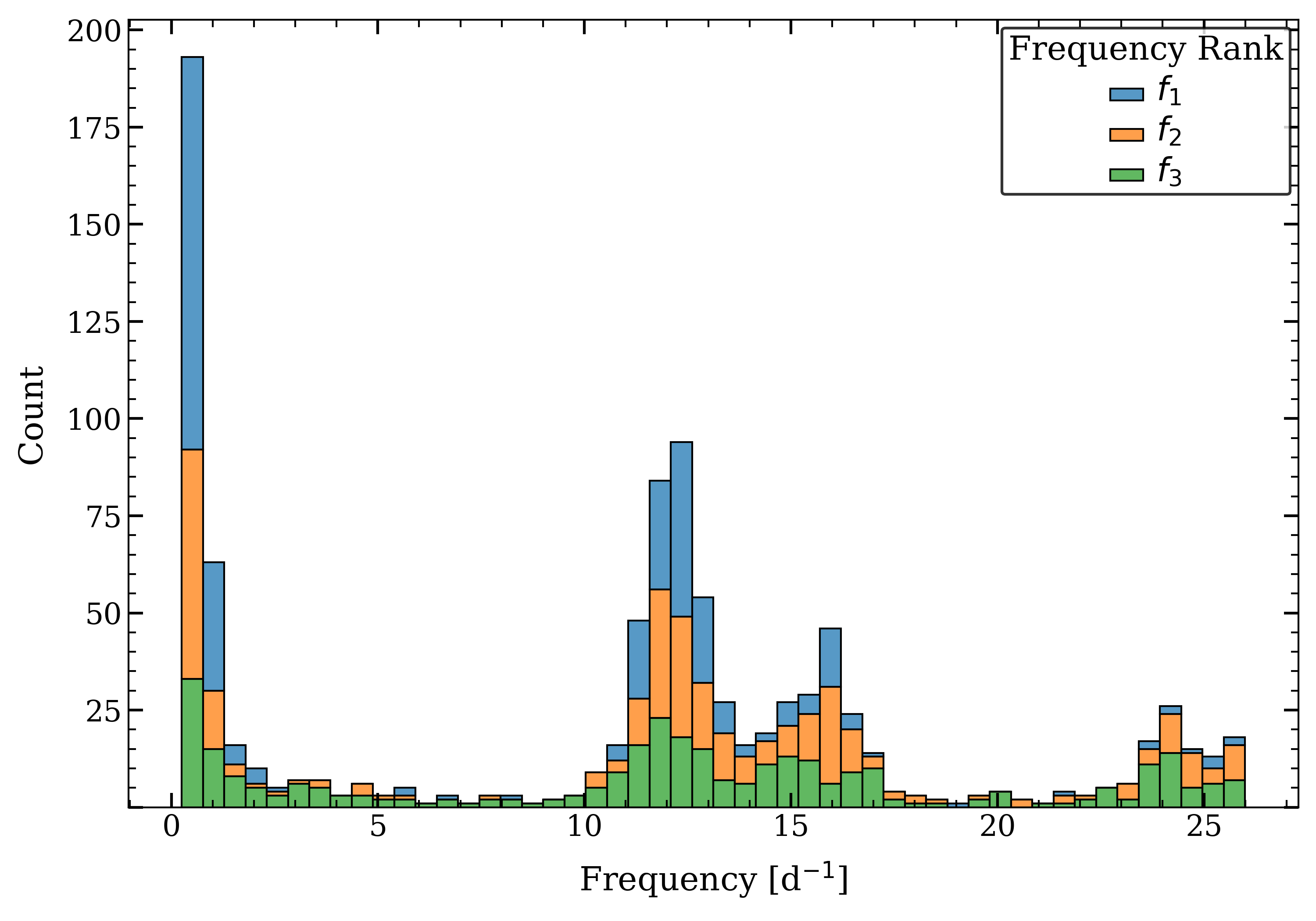}
        \caption{Official Catalog Frequencies}
        \label{fig:Hist_Freq_ufficial}
    \end{subfigure}\hfill
    \begin{subfigure}{0.32\textwidth}
        \includegraphics[width=\linewidth]{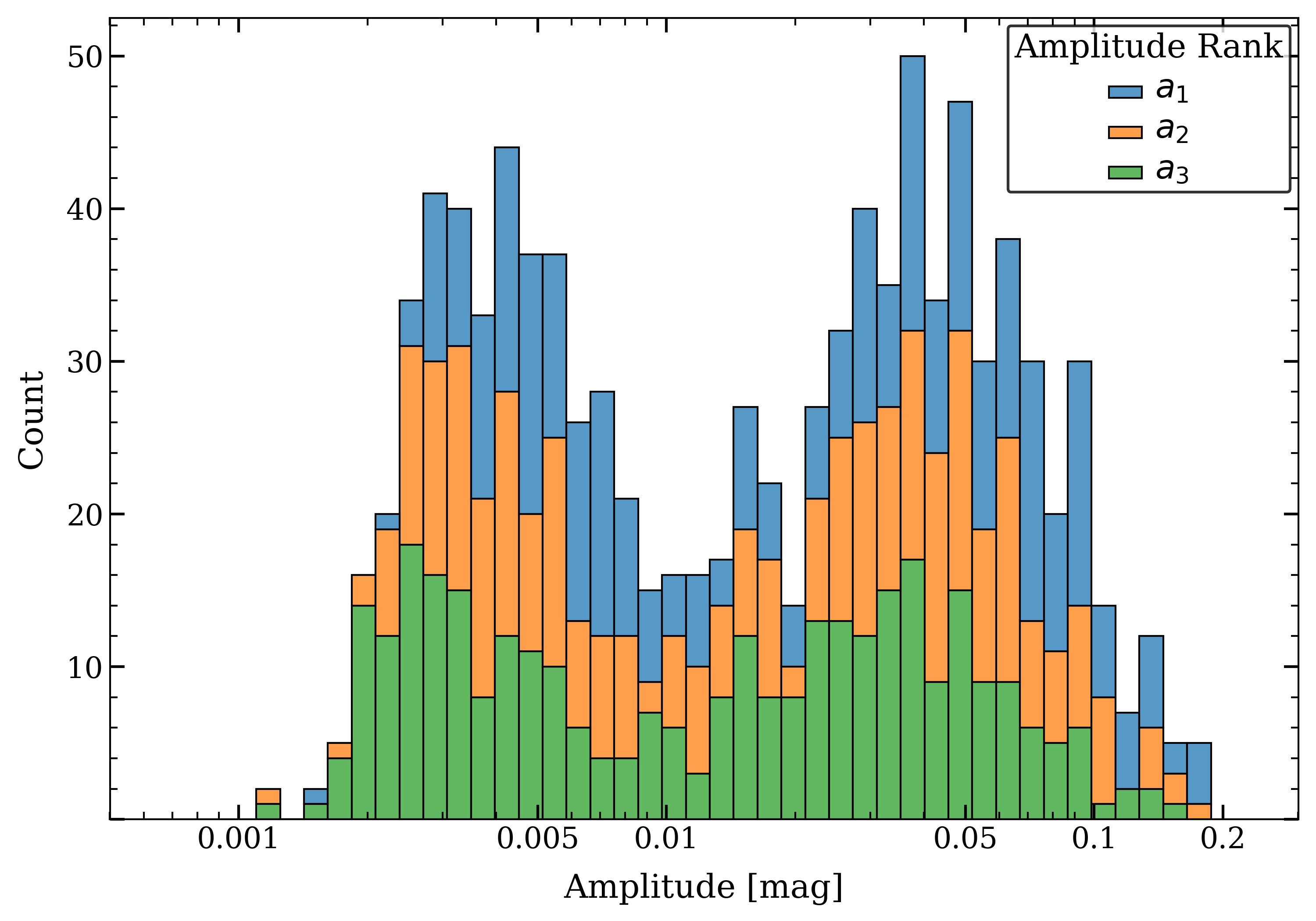}
        \caption{Official Catalog Amplitudes}
        \label{fig:Hist_Amp_ufficial}
    \end{subfigure}
    \caption{Distribution of extracted frequencies and amplitudes. \textbf{(a)} Frequency histogram for the total pipeline catalog ($\sim 1$ million sources). \textbf{(b)} Frequency histogram for the 323 sources in the official catalog. \textbf{(c)} Amplitude distribution for the 323 official sources.}
    \label{fig:combined_histograms}
\end{figure*}

\section{Spatial distribution and distances}
\label{sec:appendix_B}

\subsection{Distance compatibility with Star-Forming Regions}
\label{sec:appendix_distances}

\begin{figure*}[!htbp]
    \centering
    \includegraphics[width=0.82\linewidth]{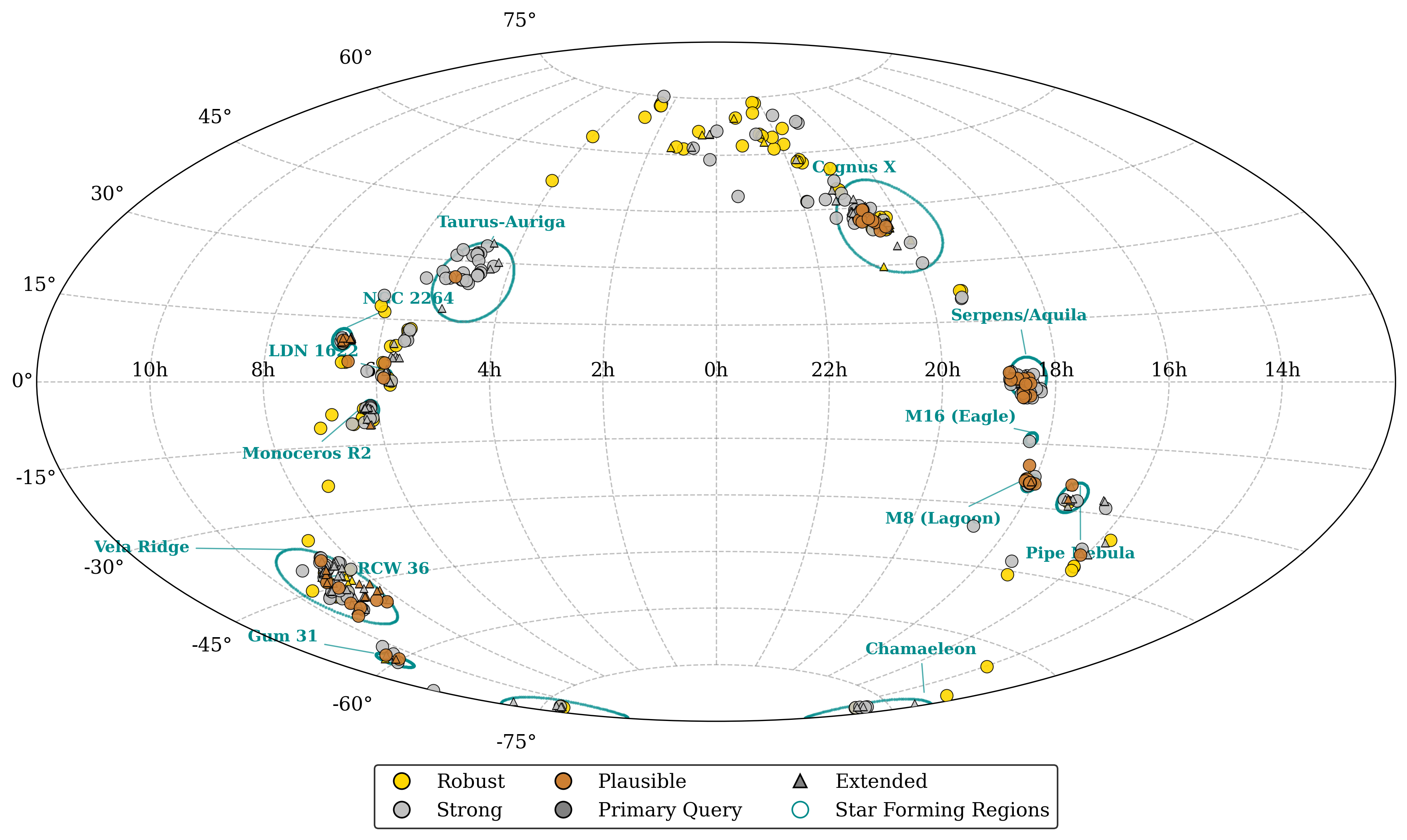}
    \caption{All-sky distribution of the analyzed pre-main sequence (PMS) pulsating candidate sample in Equatorial coordinates (RA, Dec) using an Aitoff projection. The Right Ascension axis increases toward the left, following astronomical convention. Targets are color-coded according to their multi-indicator PMS confidence score: \textit{Robust} (gold circles), \textit{Strong} (silver circles), and \textit{Plausible} (bronze circles). The marker shapes and sizes indicate the sample origin, distinguishing between the primary \textit{Gaia} DR4 query (larger circles) and the extended sample (smaller triangles). Dark cyan circles trace the spatial extent (wide boundaries) of major star-forming regions within $|b| < 15^\circ$ (listed in Table~\ref{tab:sfr_b15}), with corresponding callout lines pointing to their respective labels to avoid spatial crowding.}
    \label{fig:aitoff_skymap}

    \vspace{0.3cm} 

    \includegraphics[width=0.92\linewidth]{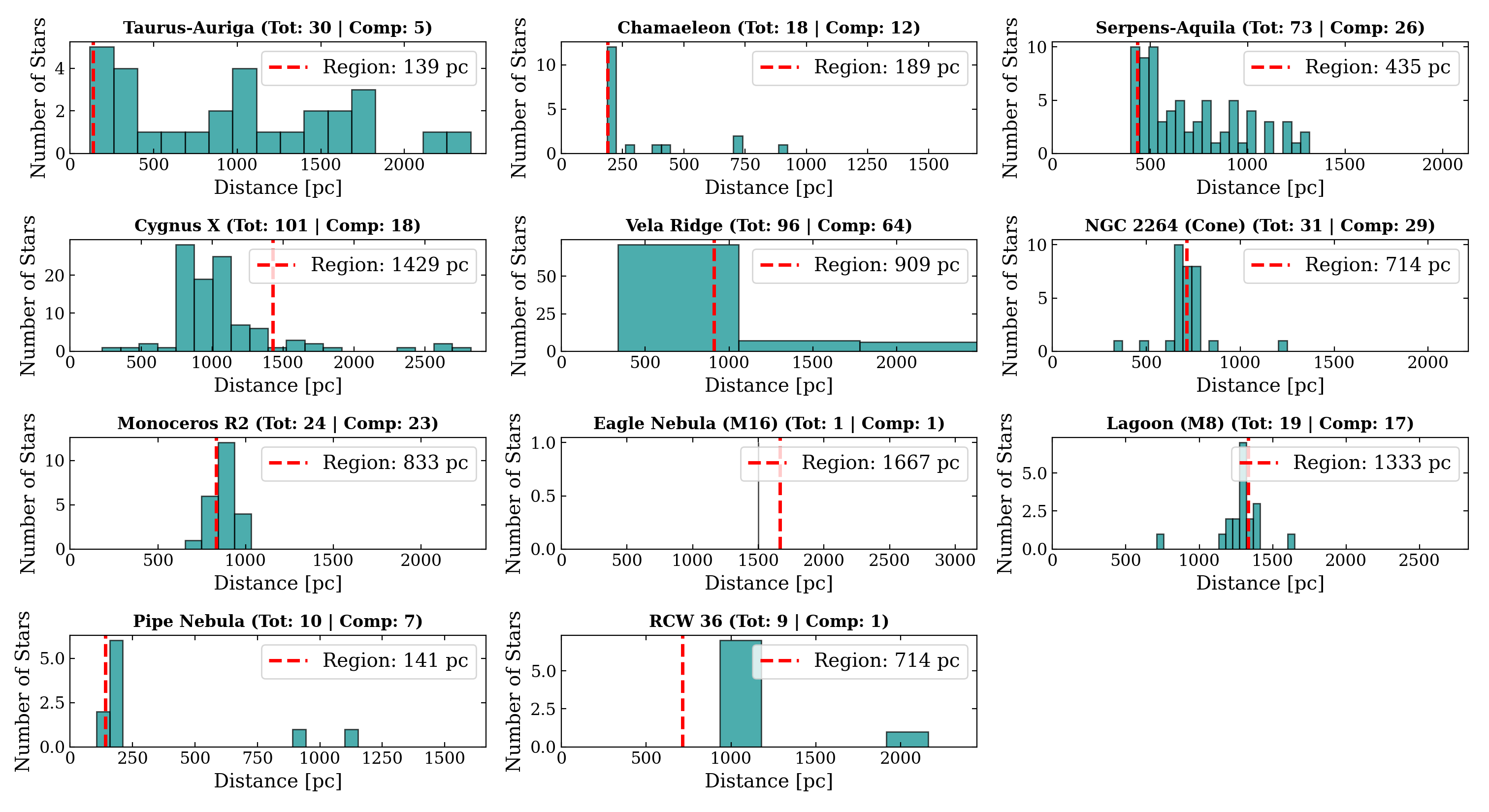}
    \caption{Distance distributions of the pre-main sequence candidates located within the wide angular boundaries of the investigated Star-Forming Regions. The distances of the individual stars (cyan bars) are derived directly from their \textit{Gaia} DR4 parallaxes ($d=1000/\varpi$, with $\varpi$ in mas). For each region, the red dashed vertical line indicates the nominal expected distance. The title of each panel reports the total number of spatially coincident targets (Tot) and the number of physically compatible sources (Comp), defined as having a distance residual within either a $3\sigma$ parallax uncertainty or a 20\% fractional tolerance of the region's distance.A full version of this catalog is available in electronic form at the CDS.}
    \label{fig:distance_histograms}
\end{figure*}

To further investigate the physical association between our \textbf{pulsating PMS} candidates and the known Star-Forming Regions (SFRs) mapped in our spatial cross-match, we performed a consistency check based on astrometric distances. For each candidate located within the wide angular radius of an SFR, we derived its geometric distance directly from the \textit{Gaia} DR4 parallax ($d=1000/\varpi$, with $\varpi$ in mas) and compared it with the nominal distance of the host region. A star was considered physically compatible with its respective SFR if its distance residual ($\Delta d$) was either within a $3\sigma$ confidence interval of its individual parallax uncertainty, or within a 20\% fractional tolerance relative to the region's distance. The latter condition was adopted to account for the intrinsic 3D depth and spatial extent of the molecular clouds. 
The overall all-sky distribution of the investigated targets is mapped in Fig.~\ref{fig:aitoff_skymap}.
Applying these criteria, we found that 203 candidates exhibit distances that are fully consistent with their host regions. The distance distributions of the candidates within each SFR, along with their nominal expected distances, are illustrated in the histograms of Fig.~\ref{fig:distance_histograms}. The complete list of the physically compatible sources, including their individual distances and corresponding residuals, is provided in Table~\ref{tab:compatible_stars}. 
Notably, the distance distribution for the Taurus-Auriga complex (Fig.~\ref{fig:distance_histograms}) exhibits a pronounced bimodal structure, with a secondary peak emerging between $800$ and $1200$~pc. Given the expansive wide-search radius adopted for this region ($10^\circ$; see Table~\ref{tab:compatible_stars}), this secondary population is naturally explained by spatial contamination from the background Perseus star-forming region, which lies adjacent in sky projection but is physically located at a significantly larger distance.

\begin{table*}
    \vspace{0.8cm} 
    \caption{List of pre-main sequence candidates physically compatible with the nominal distances of their host Star-Forming Regions.}
    \label{tab:compatible_stars}
    \centering
    \begin{tabular}{c c c c c c}
    \hline
    \hline
     Region&ID&Star Dist. (pc)&Reg. Dist. (pc)&$\Delta$Dis. (pc)& error (pc)\\
     \hline
         Taurus-Auriga  &157247170843175040 &158.9& 138.9&  20.0&   0.2\\
         Chamaeleon& 5201356337787287552&    195.0&  188.7&  6.3&    1.0  \\
         ...&...&...&...&...&...\\ 
    \hline    
    \end{tabular}
    \tablefoot{The table lists the candidates located within the wide angular boundaries of each Star-Forming Region. The stellar distances (Star Dist) and their corresponding uncertainties (Error) are derived from \textit{Gaia} DR4 parallaxes. The distance residual (Delta Dist) is the difference between the stellar distance and the nominal distance of the region (Reg Dist). A star is deemed compatible if its residual is $\le 3\sigma$ of its individual distance uncertainty or within a 20\% fractional tolerance of the region's distance. A full version of this catalog is available in electronic form at the CDS.}
\end{table*}
\section{Spectroscopic validation and $H\alpha$ profiles}
\label{sec:appendix_C}

As detailed in Sect.~\ref{sec:empirical grading}, the physical nature of our candidates is empirically classified into three primary Types (A, B, and C) based on the presence of \textit{Gaia} CU8 validation and the morphology of the $H\alpha$ line profile extracted from the XP epoch spectra. 

\begin{figure*}[!htbp]
    \centering
    \begin{subfigure}{0.48\textwidth}
        \centering
        \includegraphics[width=\linewidth]{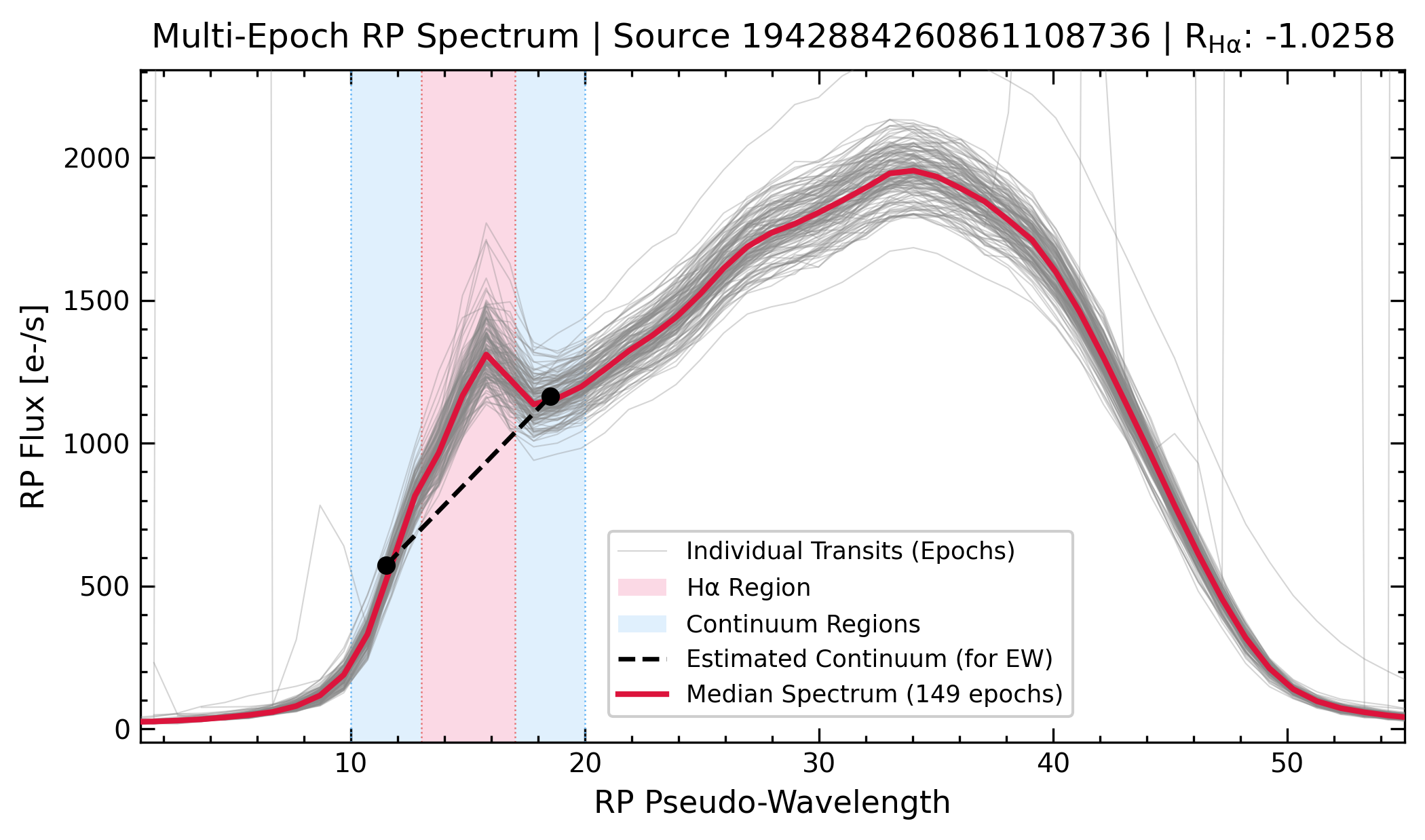} 
        \caption{Type A/B: Strong $H\alpha$ emission}
    \end{subfigure}
    \hfill
    \begin{subfigure}{0.48\textwidth}
        \centering
        \includegraphics[width=\linewidth]{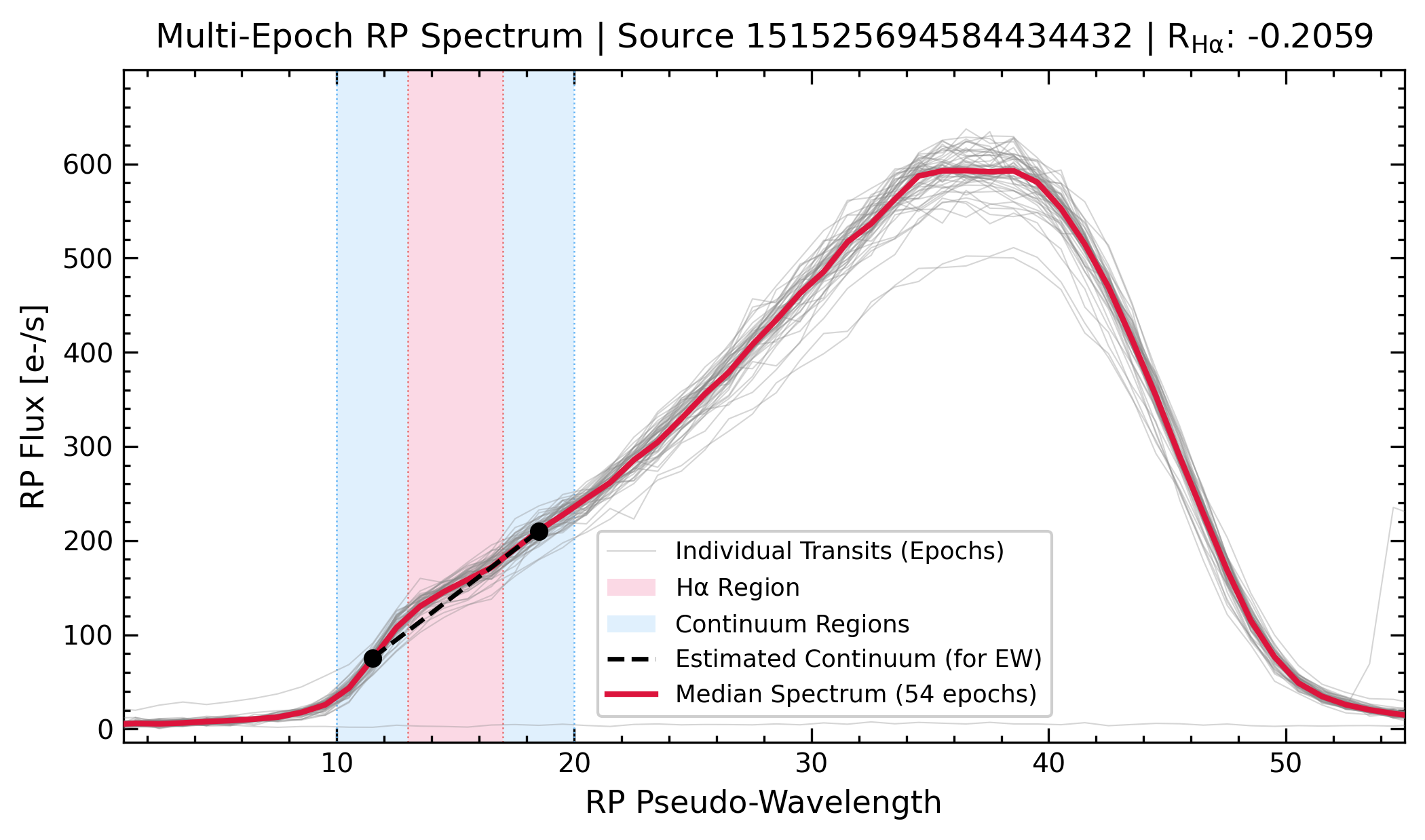}
        \caption{Type C: Filled-in $H\alpha$ profile}
    \end{subfigure}
    \caption{Examples of \textit{Gaia} XP epoch spectra used for the empirical classification of the pre-main sequence candidates (see Sect.~\ref{sec:empirical grading}). \textit{Left panel:} A source belonging to Type A or B, exhibiting a clear and strong $H\alpha$ emission line, typical of active accretion or strong chromospheric activity. \textit{Right panel:} A Type C candidate, characterized by a filled-in $H\alpha$ profile with no net absorption, indicating weaker or veiled activity compared to Types A and B. In both panels, the solid red line represents the median spectrum, while the individual epoch spectra are shown in gray.}
    \label{fig:spectra_examples}
\end{figure*}

Figure~\ref{fig:spectra_examples} illustrates typical examples of these spectroscopic classifications. The left panel shows a spectrum representative of Types A and B, characterized by a prominent $H_\alpha$ emission line. In contrast, the right panel displays a typical Type C candidate, where the $H\alpha$ line lacks strong emission but exhibits a filled-in profile, completely distinct from the deep absorption feature expected in a standard main-sequence photosphere.

\subsection{Unsupervised spectral clustering}
\label{sec:appendix_ml_clustering}

To investigate whether the morphological features of the \textit{Gaia} XP spectra correlate with the physical pulsational properties of the stars, we performed an unsupervised machine learning analysis on the entire sample of pre-main sequence candidates. For each source, we derived a representative median spectrum from all available transit epochs, projecting the valid BP and RP fluxes onto a uniform pseudo-wavelength grid. To ensure the algorithm focused strictly on the spectral shape rather than absolute flux intensities, all median spectra were normalized to a $[0, 1]$ range.

We applied Principal Component Analysis (PCA) to reduce the high dimensionality of the raw spectra (120 pseudo-wavelength pixels). PCA extracts the mathematical features that vary the most across the sample, allowing us to compress each spectrum into just 5 principal components that together explain $>99\%$ of the dataset variance. Physically, these primary components capture the fundamental morphological traits of the spectra, primarily the overall continuum slope (a proxy for the stellar temperature) and the presence or absence of emission features.

Crucially, these 5 components were then fed into a K-Means clustering algorithm instructed to blindly group the stars into 4 natural, morphologically distinct classes. During this phase, the algorithm operated completely independently of our prior photometric analysis: it had no knowledge of the pulsational labels ($\delta$ Sct, $\gamma$ Dor, or Hybrid) assigned to each star.

\begin{figure*}[!htbp]
    \centering
    \includegraphics[width=1\linewidth]{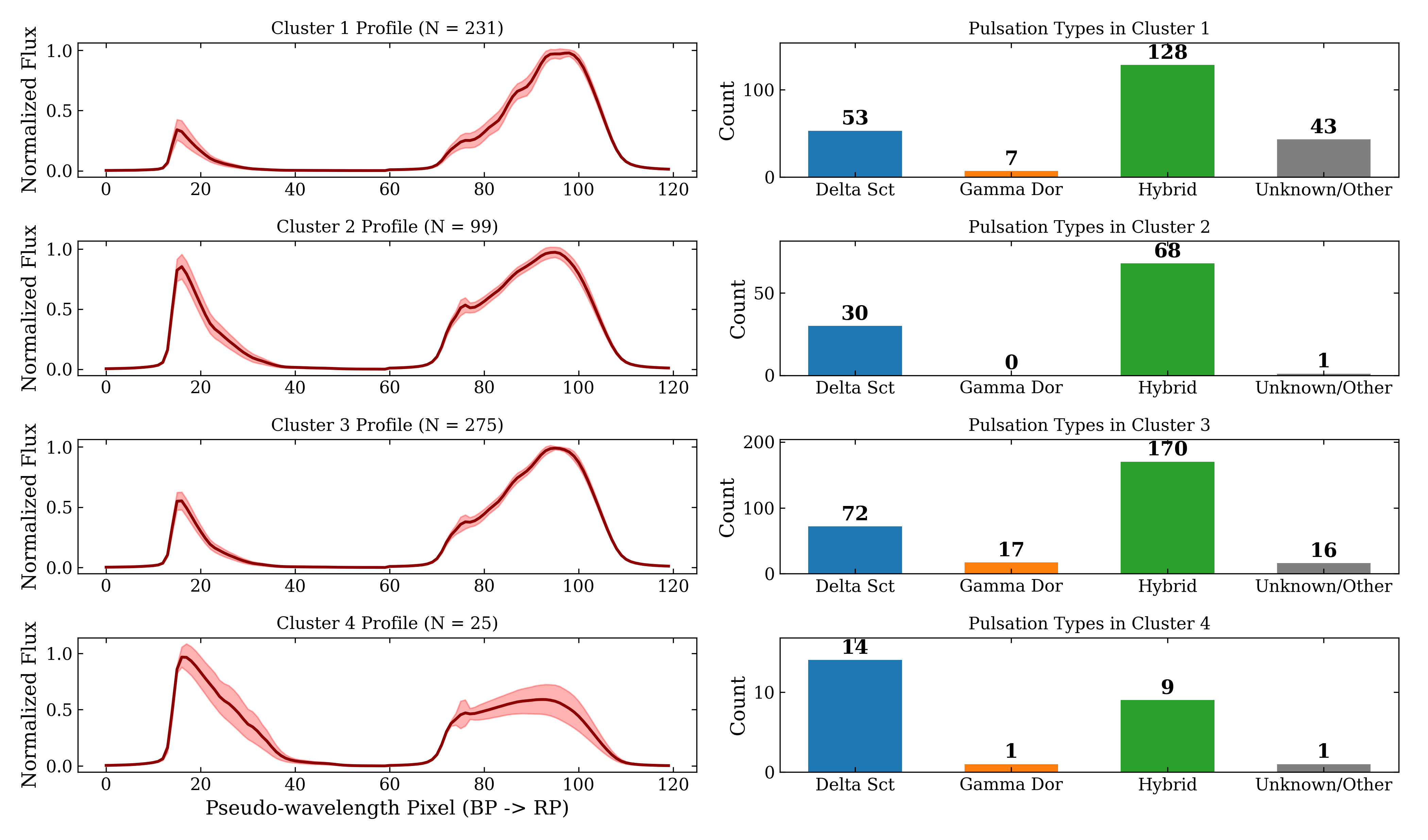}
    \caption{Results of the unsupervised K-Means clustering applied to the normalized \textit{Gaia} XP median spectra of our sample. The solid black line in each panel represents the mean normalized profile of the cluster, while the shaded color bands indicate the $1\sigma$ standard deviation. The text box within each panel details the specific composition of the cluster in terms of pulsational types ($\delta$ Sct, $\gamma$ Dor, and Hybrids) as derived from our primary classification. }
\label{fig:ml_spectral_clusters}
\end{figure*}

Only after the spectral clusters were defined, we cross-matched them with our variability catalog. The results of this unsupervised classification, shown in Fig.~\ref{fig:ml_spectral_clusters}, reveal a clear statistical trend linking the spectral morphology to the stellar excitation mechanisms. Rather than a rigid separation, the clusters show a gradual transition, which is physically expected. For instance, Cluster 4 identifies the "bluest" targets (where the BP peak is comparable to the RP peak), which exhibit a higher fraction of hotter $\delta$ Sct pulsators. Conversely, Clusters 1 and 3 gather cooler targets with a dominant red RP continuum, where Hybrid and $\gamma$ Dor pulsators are significantly more prevalent. The observed mixing among classes, particularly for Hybrid stars, perfectly reflects their physical nature: since Hybrids inherently share the surface temperatures of the cooler $\delta$ Sct and hotter $\gamma$ Dor boundaries, their low-resolution spectra naturally overlap. This independent spectral clustering successfully recovers the broad temperature-pulsation dependency across the pre-main sequence instability strip, providing a solid, independent validation of our photometric classification.

\end{document}